\documentclass[conference]{IEEEtran}

\IEEEoverridecommandlockouts
\usepackage{graphicx} 
\usepackage{amssymb}
\usepackage{cite}
\usepackage{booktabs}  
\usepackage{url}
\usepackage{multirow}
\usepackage{threeparttable}
\usepackage[nointegrals]{wasysym}
\usepackage{tikz}
\usepackage{xcolor}
\usepackage{xurl}
\usepackage[draft,bookmarks=false]{hyperref}
\usepackage{tabularx}
\usepackage{graphicx}
\usepackage[caption=false,font=footnotesize]{subfig}

\usetikzlibrary{arrows.meta,positioning,fit,calc}
\usepackage[most]{tcolorbox}

\newtcolorbox{findingbox}[1]{
    enhanced,
    colback=blue!3!white,
    frame hidden,
    borderline west={1.2pt}{0pt}{blue!45!black},
    sharp corners,
    boxrule=0pt,
    boxsep=0pt,
    left=6pt,
    right=6pt,
    top=5pt,
    bottom=5pt,
    before skip=6pt,
    after skip=6pt,
    fontupper=\normalfont,
    before upper={\noindent\textbf{Finding #1.}\ }
}

\begin{document}

\title{Understanding Stablecoin Depegging through Role-Aware Fund Flow Analysis}

\author{
Yuexin Xiang$^{1,2}$,
Wenxuan Wang$^{3}$,
Yuquan Li$^{2,4}$,
Tsz Hon Yuen$^{1}$,
Andreas Deppeler$^{5}$,
Qin Wang$^{2,6}$
\\[1ex]
\IEEEauthorblockA{$^{1}$ Faculty of Information Technology, Monash University, Melbourne, Australia}
\IEEEauthorblockA{$^{2}$ Digital Finance CRC, Sydney, Australia}
\IEEEauthorblockA{$^{3}$ School of Physics, Peking University, Beijing, China}
\IEEEauthorblockA{$^{4}$ Faculty of Business and Economics, The University of Melbourne, Melbourne, Australia}
\IEEEauthorblockA{$^{5}$ School of Business, Monash University, Bandar
Sunway, Malaysia}
\IEEEauthorblockA{$^{6}$ CSIRO, Sydney, Australia}
}


\maketitle

\begin{abstract}
Stablecoins support trading and settlement on blockchains, yet can lose their pegs during periods of stress. While price deviations reveal this instability, the fund movements preceding depegging remain poorly understood. We propose a role-aware measurement framework that examines fund flows involving exchanges and issuers based on participants' prior transfer activity. The resulting flow and activity measures are compared against recent historical baselines. We apply this framework to 45,996,223 USDT and USDC transfer events above minimum value thresholds on Ethereum from May 2022 to June 2023, covering USDT stress during the TerraUSD collapse and USDC depegging following the Silicon Valley Bank failure. Both episodes exhibited heightened transfer activity despite opposite exchange net flow directions. Large-transfer and unidentified-transfer count anomalies were more frequent before depegging than outside event windows. Participant-level analysis revealed offsetting exchange flows and identified established whales as the dominant contributors to issuer-directed net inflows across both episodes. Overlap analysis further showed that some aggregate and role-specific measures captured largely the same anomalous activity. These findings provide a more interpretable view of emerging stablecoin stress through role-aware fund flow analysis.
\end{abstract}


\section{Introduction}
\label{sec:introduction}

Stablecoins have become a major settlement asset on public blockchains, supporting cryptocurrency trading and decentralized finance with a market capitalization exceeding USD 250 billion \cite{ling2025sok,sankaewtong2026tracing}. Their stability depends on redemption and arbitrage mechanisms together with continued market confidence \cite{lyons2023keeps,potter2024drives}, yet this stability can break abruptly. The TerraUSD collapse of May 2022 erased approximately USD 50 billion within days, while USDC traded near USD 0.88 in March 2023 after Circle disclosed reserves held at the failed Silicon Valley Bank \cite{liu2023anatomy,briola2023anatomy,deblasis2023intelligent}. Such episodes can exhibit run-like dynamics as holders react to perceived threats to the peg, creating rapid shifts in stablecoin demand and fund movements \cite{diamond1983bank,gorton2023taming,ahmed2024public}.

Price dislocation is the most visible sign of stablecoin instability, but it reveals little about how funds move as stress develops. Public blockchains record token transfers directly, making it possible to trace stablecoin flows across exchanges and issuer-controlled addresses. Existing studies have used such data to reconstruct major stress events and examine holder behavior around completed runs \cite{liu2023anatomy,sankaewtong2026tracing}. This raises a broader empirical question: how do on-chain fund flows change as a stablecoin approaches depegging?

Existing research provides only a partial answer. Market-based studies examine price deviations and broader market conditions to assess depegging risk \cite{lee2025stablecoin,gadzinski2024break,grobys2022tether}. Event studies using blockchain data reconstruct fund movements during individual crises \cite{liu2023anatomy,sankaewtong2026tracing}, but provide limited cross-event evidence on how these movements evolve before price dislocation. In particular, the extent to which aggregate flows conceal underlying participant behavior remains insufficiently understood.

Blockchain analytics provides useful tools for interpreting transaction behavior. Entity attribution makes it possible to identify transfers involving known exchanges or issuer-controlled addresses \cite{meiklejohn2013fistful,victor2020address,xiang2024babd}. Related work also suggests that large transfer activity may contain information about emerging market stress \cite{mukhia2025early,herremans2022forecasting}. However, how these measurements relate to one another
before depegging remains insufficiently understood.
In particular, aggregate net flows can obscure opposing
fund movements, while multiple anomalous measures may
reflect overlapping activity.

We examine stablecoin depegging through transaction-level on-chain fund flows. Transfers are organized by their interaction with exchange or issuer addresses, which we refer to as endpoints, and participant roles are determined from prior observed activity. Comparing these measurements with historical
baselines allows us to examine which changes precede
depegging and how frequently they occur outside event
windows. We further assess whether different measures
capture overlapping anomalous observations. Our main contributions are as follows:
\begin{itemize}
    \item We propose a role-aware framework using prior address activity to attribute stablecoin flows involving exchanges or issuers to participant groups, revealing fund movements obscured by aggregate net flows before depegging.
    \item We analyze 45,996,223 retained Ethereum transfer events and find that large-transfer and unidentified-transfer count anomalies were approximately 10--19 times as frequent before depegging as outside event windows. Their continuous anomaly episodes extending to onset began earlier than those of exchange activity.
    \item We characterize participant-specific fund flows across both depegging episodes, revealing differences in exchange-directed movements that are obscured by aggregate net flows. We further identify established whales as the dominant contributors to issuer-directed net inflows.
\end{itemize}

The remainder of this paper is organized as follows.
Section~\ref{sec:related} reviews related work.
Section~\ref{sec:methodology} presents the proposed role-aware measurement framework.
Section~\ref{sec:evaluation} examines fund flow patterns and anomalies across the two depegging episodes.
Section~\ref{sec:discussion} discusses the robustness, implications, and limitations of our findings.
Finally, Section~\ref{sec:conclusion} concludes the paper.

\section{Related Work}
\label{sec:related}

\subsection{Stablecoin Stability and Depegging}

Research on stablecoin stability has examined how different designs maintain their pegs and why these mechanisms fail under stress. Prior studies analyze collateral structures and peg mechanisms \cite{moin2020sok,clark2020demystifying,ling2025sok}, while theoretical work investigates deleveraging spirals and depeg equilibria \cite{klagesmundt2021instability,klagesmundt2020stablecoins,potter2024drives}. Arbitrage has also been examined as a mechanism for maintaining price stability \cite{lyons2023keeps}. Stablecoins have further been studied as privately issued money exposed to run-like behavior, with particular attention to redemption dynamics and confidence shocks \cite{gorton2023taming,anadu2023runs,ahmed2024public,bertsch2023stablecoins,ma2023stablecoin,eichengreen2025devaluation}.

Empirical event studies provide detailed accounts of major depegging episodes. The Terra collapse has been examined through transaction activity and market behavior \cite{liu2023anatomy,uhlig2022lunatic,briola2023anatomy}, while studies of the March 2023 USDC episode trace how the Silicon Valley Bank failure propagated into stablecoin markets \cite{deblasis2023intelligent,sankaewtong2026tracing,fed2025shadow}. These studies show that depegging is accompanied by substantial changes in holder behavior and on-chain activity, although the observed patterns depend on the stablecoin design and the source of market stress. Most, however, focus on a single episode, which limits comparison across events.

A separate line of work identifies instability from market-level information. Lee et al.~\cite{lee2025stablecoin} use machine learning on cryptocurrency prices, trading activity and sentiment to estimate depegging risk. Gadzinski et al.~\cite{gadzinski2024break} examine co-instability and structural breaks across stablecoins, while volatility transmission has been studied in relation to Tether activity \cite{grobys2022tether}. These approaches show that depegging leaves measurable signals in market data, but they do not observe how funds move between participants during stress.

\subsection{On-Chain Fund Flow Analysis}

Blockchain transaction data enables economic activity to be examined at the address and entity level. Early work developed clustering and attribution techniques for Bitcoin \cite{ron2013quantitative,meiklejohn2013fistful}, and later studies extended these techniques to Ethereum and ERC-20 token networks \cite{victor2020address,chen2020traveling}. Labeled address datasets further support the study of behavioral differences between entities \cite{xiang2024babd}, and similar techniques are widely used in financial forensics and illicit-account detection \cite{weber2019antimoney,elmougy2023demystifying,juvinski2026stableaml}. Such attribution underlies the identification of exchange and issuer endpoints in this work.

Fund-flow studies show that transaction activity can also contain information about market conditions. Stablecoin issuance and issuer-related flows have been associated with cryptocurrency prices and market responses \cite{griffin2020bitcoin,wei2018impact,ante2021influence}. Large-holder transactions have been used to forecast volatility spikes \cite{herremans2022forecasting}. More recent work shows that changes in stablecoin transfer activity can appear before corresponding changes in exchange trading volume \cite{mukhia2025early}. Together, these studies motivate examining stablecoin stress directly through the movement of funds rather than relying only on price observations.

\smallskip
\noindent\textbf{Research Gap.}
Prior on-chain studies largely reconstruct stablecoin crises, leaving the roles of different participants in pre-depegging fund movements poorly understood. How role-specific movements relate to aggregate net flows, and whether different on-chain measures capture distinct anomalies, remains unclear. We examine exchange- and issuer-directed flows by participant role and compare anomaly timing and overlap across the USDT and USDC episodes.

\section{Measurement Framework}
\label{sec:methodology}

We propose a framework that measures stablecoin on-chain activity and directional flows between participant groups and
endpoints, using recent historical baselines to identify
anomalies before depegging. Table~\ref{tab:notation}
summarizes the main notation; other symbols are defined
where they first appear.

\begin{table*}[!t]
\centering
\footnotesize
\setlength{\tabcolsep}{3pt}
\renewcommand{\arraystretch}{1.20}
\caption{Summary of notation. Measures indexed by $\tau$ are computed over $\mathcal{T}_\tau$.}
\label{tab:notation}

\begin{tabularx}{\textwidth}{
@{}
>{\centering\arraybackslash}m{1.15cm}
>{\raggedright\arraybackslash}X
@{\hspace{0.7em}}
>{\centering\arraybackslash}m{1.15cm}
>{\raggedright\arraybackslash}X
@{}
}
\toprule
\textbf{Symbol} & \textbf{Definition} & \textbf{Symbol} & \textbf{Definition} \\
\midrule

$x_i$
& The $i$-th transfer event,
$x_i=(a_i^s,a_i^r,v_i,t_i)$, with sender $a_i^s$, receiver $a_i^r$,
value $v_i$ and timestamp $t_i$.
&
$\mathcal{X}$
& Set of retained transfers after value thresholding.
\\

$\mathcal{E}$
& Set of known exchange-controlled addresses.
&
$\mathcal{I}$
& Set of known issuer-controlled addresses.
\\

$\mathcal{W}_t$
& Established whales: addresses with a retained transfer of at least $\theta_W$ before $t$.
&
$\mathcal{N}_t$
& Established non-whales: addresses with prior retained activity but no transfer of at least $\theta_W$ up to and including $t$.
\\

$\theta_W$
& Value threshold for whale classification.
&
$\theta_L$
& Value threshold for large-transfer counts.
\\

$\tau$
& Evaluation time on a regular grid.
&
$\mathcal{T}_\tau$
& Trailing window $[\tau-\Delta,\tau)$ of length $\Delta$.
\\

$H$
& Number of previous evaluations in the baseline.
&
$\alpha$
& Baseline quantile used as the anomaly threshold.
\\

$E_\tau^R$
& Net flow from role $R\in\{W,N\}$ toward exchanges.
&
$I_\tau^R$
& Net flow from role $R\in\{W,N\}$ toward issuer addresses.
\\

$A_\tau^{V}$
& Gross exchange activity by value, summing inflows and outflows.
&
$A_\tau^{C}$
& Gross exchange activity by count, summing inflows and outflows.
\\

$I_\tau$
& Aggregate issuer net flow, inflows minus outflows.
&
$L_\tau$
& Number of retained transfers with $v_i\geq\theta_L$.
\\

$U_\tau$
& Number of retained unidentified transfers.
&
$\tau_d$
& Depegging onset: first evaluation time whose price candle closes below USD~0.99.
\\

\bottomrule
\end{tabularx}
\end{table*}

\subsection{Preliminaries}
\label{subsec:preliminaries}

\smallskip
\noindent\textbf{Transfer Classification.}
We classify transfer events based on their interactions with known endpoints. Transfers involving exchange or issuer addresses are categorized as inflows or outflows according to their direction, while transfers involving the zero address are identified as \emph{Mint} or \emph{Burn}. Transfers without identified endpoint interactions are treated as unidentified transfers. These categories support the activity and fund-flow measures defined below. \emph{Mint} and \emph{Burn} primarily apply to USDC, as USDT records issuance and redemption through contract-specific events.

\smallskip
\noindent\textbf{Transfer Value Thresholding.}
We retain unidentified transfers when $v_i \geq \theta_U$, where $\theta_U=\$250$. This threshold follows the retail-transaction definition used by Visa~\cite{visa2026retail}, which uses \$250 as the 95th-percentile boundary for identified retail stablecoin transactions. Transfers involving issuer or exchange addresses, as well as Mint and Burn transfers, are retained when $v_i\geq\theta_E$, where $\theta_E=\$1{,}000$ corresponds to the upper boundary of small-retail transfers in the Chainalysis transaction-size taxonomy~\cite{chainalysis2021ecosystem}. We denote the resulting set of retained transfers by $\mathcal{X}$; all measures below are computed over $\mathcal{X}$. 

We further define $\theta_L=\$1$ million as the large-value threshold, consistent with the institutional-transfer boundary used in the same taxonomy~\cite{chainalysis2021ecosystem}. Participant classification in Section~\ref{subsec:roles} uses a whale threshold $\theta_W$ of the same value; the two are kept separate so that $\theta_L$ can be varied without changing participant roles. Because USDT and USDC remain close to their USD pegs for most of the observation period, token amounts approximate their corresponding USD values.

\smallskip
\noindent\textbf{Evaluation Windows.}
Because issuer-related and large-value transfers are infrequent within 15-minute intervals, measures are evaluated every 15 minutes over a longer trailing window. At evaluation time $\tau$, they aggregate retained transfers in $\mathcal{T}_\tau=[\tau-\Delta,\tau)$, where $\tau-k$ denotes the $k$-th preceding evaluation. Setting $\Delta$ to one day (Section~\ref{subsec:dataset}) covers a full daily cycle, and excluding $\tau$ ensures that each evaluation uses only past transfers.

\subsection{Participant Classification}
\label{subsec:roles}

The transfer classes in Section~\ref{subsec:preliminaries} identify interactions with known issuer and exchange endpoints. For the remaining addresses, we further distinguish participant types according to their observed transaction histories. Let $t_a^{A}$ denote the time of the first retained transfer involving address $a$, and let $t_a^{W}$ denote the time of the first retained transfer involving $a$ with value at least $\theta_W$. We set $t_a^{W}=\infty$ if no such transfer has occurred.

At time $t$, address $a$ is classified as an \emph{established whale} if

\begin{equation}
a\in\mathcal{W}_t
\iff
t_a^{W}<t .
\end{equation}

An address is classified as an \emph{established non-whale} if it has prior observed activity and has not exhibited whale-level activity up to and including $t$:

\begin{equation}
a\in\mathcal{N}_t
\iff
t_a^{A}<t
\;\land\;
t_a^{W}>t .
\end{equation}

The temporal condition ensures that whale status is assigned only from earlier transfers. An address making its first $\theta_W$-level transfer at time $t$ is therefore not treated as an established whale for that transfer, nor as an established non-whale. Such first whale-level transfers, together with transfers by addresses without prior retained activity, remain outside the two established participant classes and are still captured by the aggregate activity measures defined below.

\subsection{Fund Flow Construction}
\label{subsec:flows}

With participant identities established over time, we next reconstruct how stablecoins move between these participants and labeled endpoints. Retained transfers are aggregated over the trailing windows $\mathcal{T}_\tau$ defined in Section~\ref{subsec:preliminaries}. For each transfer $x_i$, the participant role is evaluated at its timestamp $t_i$. Let $R\in\{W,N\}$ denote the participant role, and let $\mathcal{R}_{t_i}$ denote the corresponding address set at time $t_i$.

\smallskip
\noindent\textbf{Exchange-Directed Flows.}
The flow from role $R$ to exchanges during $\mathcal{T}_\tau$ is

\begin{equation}
F_{\tau}^{R\rightarrow E}
=
\sum_{i:\,x_i\in\mathcal{X},\,t_i\in\mathcal{T}_\tau}
v_i
\mathbf{1}
\left[
a_i^s\in\mathcal{R}_{t_i}
\right]
\mathbf{1}
\left[
a_i^r\in\mathcal{E}
\right].
\end{equation}

The reverse flow $F_{\tau}^{E\rightarrow R}$ is defined analogously. Their difference gives the exchange-directed net flow

\begin{equation}
E_{\tau}^{R}
=
F_{\tau}^{R\rightarrow E}
-
F_{\tau}^{E\rightarrow R}.
\end{equation}

Positive $E_{\tau}^{R}$ indicates net movement from participant role $R$ toward exchange-controlled addresses.

\smallskip
\noindent\textbf{Issuer-Directed Flows.}
The flow from role $R$ to issuer-controlled addresses is

\begin{equation}
F_{\tau}^{R\rightarrow I}
=
\sum_{i:\,x_i\in\mathcal{X},\,t_i\in\mathcal{T}_\tau}
v_i
\mathbf{1}
\left[
a_i^s\in\mathcal{R}_{t_i}
\right]
\mathbf{1}
\left[
a_i^r\in\mathcal{I}
\right].
\end{equation}

The reverse flow $F_{\tau}^{I\rightarrow R}$ is again defined by reversing the sender and receiver conditions. We define the issuer-directed net flow as

\begin{equation}
I_{\tau}^{R}
=
F_{\tau}^{R\rightarrow I}
-
F_{\tau}^{I\rightarrow R}.
\end{equation}

Positive $I_{\tau}^{R}$ indicates net movement from participant role $R$ toward issuer-controlled addresses. Keeping exchange and issuer endpoints separate preserves differences in how the same participant group moves funds across these destinations.

\subsection{On-Chain Stress Measures}
\label{subsec:measures}

The directional flows above describe where funds move and which participant groups are involved. We complement them with aggregate measures that capture the intensity of stablecoin activity within each window.

\smallskip
\noindent\textbf{Exchange Activity.}
Let $F_{\tau}^{*\rightarrow E}$ and $F_{\tau}^{E\rightarrow *}$ denote the total values of retained transfers in $\mathcal{T}_\tau$ classified as \emph{Exchange Inflow} and \emph{Exchange Outflow}, respectively. Exchange activity by transferred value is defined as

\begin{equation}
A_{\tau}^{V}
=
F_{\tau}^{*\rightarrow E}
+
F_{\tau}^{E\rightarrow *}.
\end{equation}

Let $C_{\tau}^{*\rightarrow E}$ and $C_{\tau}^{E\rightarrow *}$ denote the corresponding numbers of transfer events. Exchange activity by count is

\begin{equation}
A_{\tau}^{C}
=
C_{\tau}^{*\rightarrow E}
+
C_{\tau}^{E\rightarrow *}.
\end{equation}

These two measures capture exchange-related activity even when large inflows and outflows occur within the same window. The corresponding aggregate exchange net flow is

\begin{equation}
E_{\tau}
=
F_{\tau}^{*\rightarrow E}
-
F_{\tau}^{E\rightarrow *}
=
E_{\tau}^{W}+E_{\tau}^{N}+E_{\tau}^{\varnothing},
\end{equation}

where $E_{\tau}^{\varnothing}$ denotes the exchange net flow not attributed to either established participant role.

\smallskip
\noindent\textbf{Issuer Net Flow.}
Aggregate movement at issuer-controlled addresses is summarized by

\begin{equation}
I_{\tau}
=
F_{\tau}^{*\rightarrow I}
-
F_{\tau}^{I\rightarrow *},
\end{equation}

where $F_{\tau}^{*\rightarrow I}$ and $F_{\tau}^{I\rightarrow *}$ are the total values of \emph{Issuer Inflow} and \emph{Issuer Outflow}. Positive $I_\tau$ indicates net movement toward issuer-controlled addresses.

\smallskip
\noindent\textbf{Large-Value and Unidentified Activity.}
Large-value transfer activity is measured by the number of retained transfers reaching the threshold $\theta_L$, including Mint and Burn transfers:

\begin{equation}
L_{\tau}
=
\sum_{i:\,x_i\in\mathcal{X},\,t_i\in\mathcal{T}_\tau}
\mathbf{1}
\left[
v_i\geq\theta_L
\right].
\end{equation}

Let $\mathcal{U}$ denote the set of retained unidentified transfers. Their activity count is

\begin{equation}
U_{\tau}
=
\sum_{i:\,t_i\in\mathcal{T}_\tau}
\mathbf{1}
\left[
x_i\in\mathcal{U}
\right].
\end{equation}

Together with $E_\tau^R$ and $I_\tau^R$, these measures provide a time-varying description of stablecoin activity from aggregate and participant-specific perspectives.

\smallskip
\noindent\textbf{Historical Baseline.}
The raw measures above operate on different scales and exhibit different levels of normal activity. For each measure $M_\tau$, we therefore construct a trailing historical baseline from its previous $H$ evaluations, treated as a multiset:

\begin{equation}
\mathcal{B}_{\tau}^{M}
=
\left\{
M_{\tau-k}:
k=1,\dots,H
\right\}.
\end{equation}

\smallskip
\noindent\textbf{Anomaly Rule.}
An observation is identified as an upper-tail anomaly if

\begin{equation}
M_\tau
>
\hat{q}_{\alpha}\!\left(\mathcal{B}_{\tau}^{M}\right),
\end{equation}

where $\hat{q}_{\alpha}$ is the empirical $\alpha$-quantile of the baseline with linear interpolation. The rule places each flow or activity measure relative to its own recent behavior. It is one-sided: for net flows, only unusually large movements toward an endpoint are identified.

\smallskip
\noindent\textbf{Depegging Onset.}
Let $p_\tau$ denote the closing price of the 15-minute candle opening at $\tau$. The depegging onset is

\begin{equation}
\tau_d
=
\min\left\{\tau:\ p_\tau<0.99\right\},
\end{equation}

evaluated within each event period. The threshold corresponds to a 1\% deviation below the peg, a common cutoff in depeg analyses~\cite{polizu2023stablecoins,kosse2023stablecoin}. Because $\mathcal{T}_\tau=[\tau-\Delta,\tau)$, any evaluation with $\tau\leq\tau_d$ uses only transfers made before the first sub-peg candle opens.

\section{Empirical Analysis}
\label{sec:evaluation}

We apply the proposed framework to examine how on-chain fund flows and activity anomalies evolve before stablecoin depegging. By comparing these measures with recent historical baselines, we identify pre-onset changes and assess their implications for stablecoin stress monitoring.

\subsection{Experimental Setup}
\label{subsec:dataset}

\begin{figure*}[!htbp]
    \centering
    \subfloat[USDT exchange activity.\label{fig:usdt_exchange}]{%
        \includegraphics[width=0.24\textwidth]{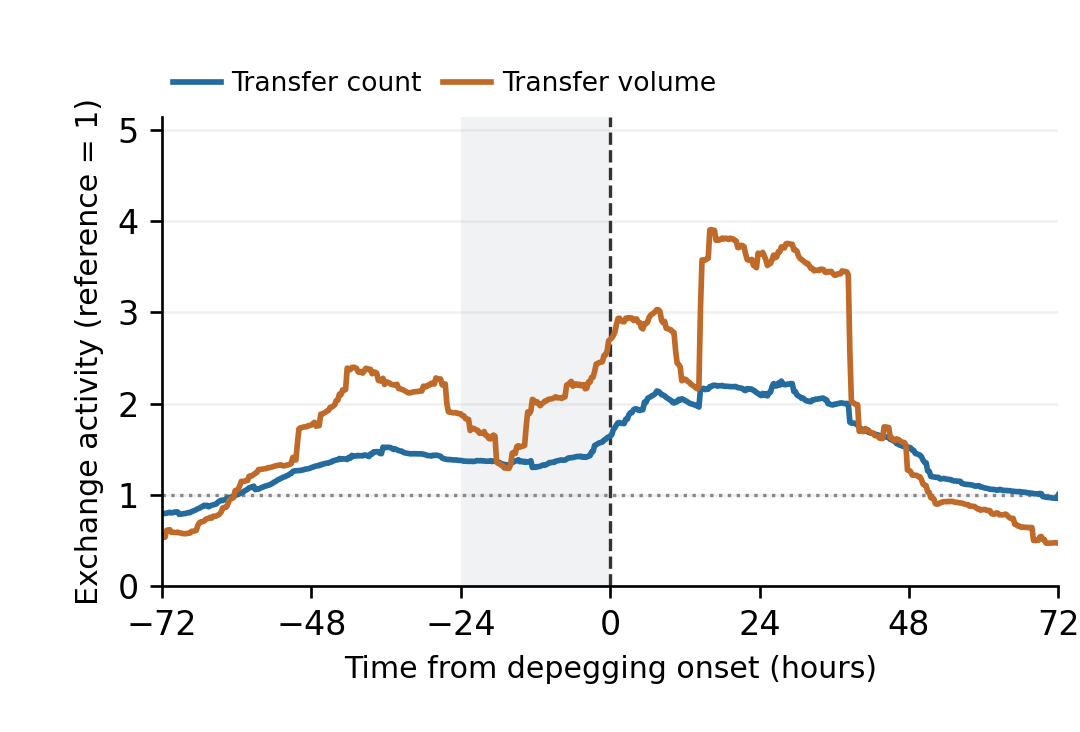}
    }\hfill
    \subfloat[USDC exchange activity.\label{fig:usdc_exchange}]{%
        \includegraphics[width=0.24\textwidth]{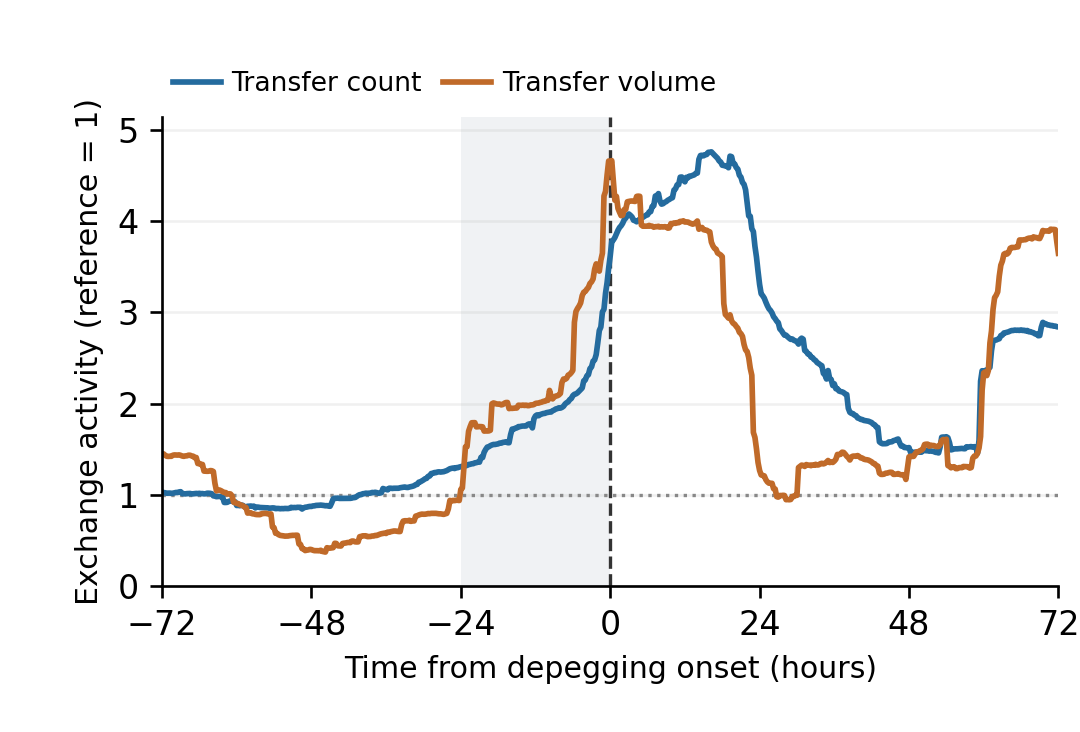}
    }\hfill
    \subfloat[USDT large-transfer activity.\label{fig:usdt_large}]{%
        \includegraphics[width=0.24\textwidth]{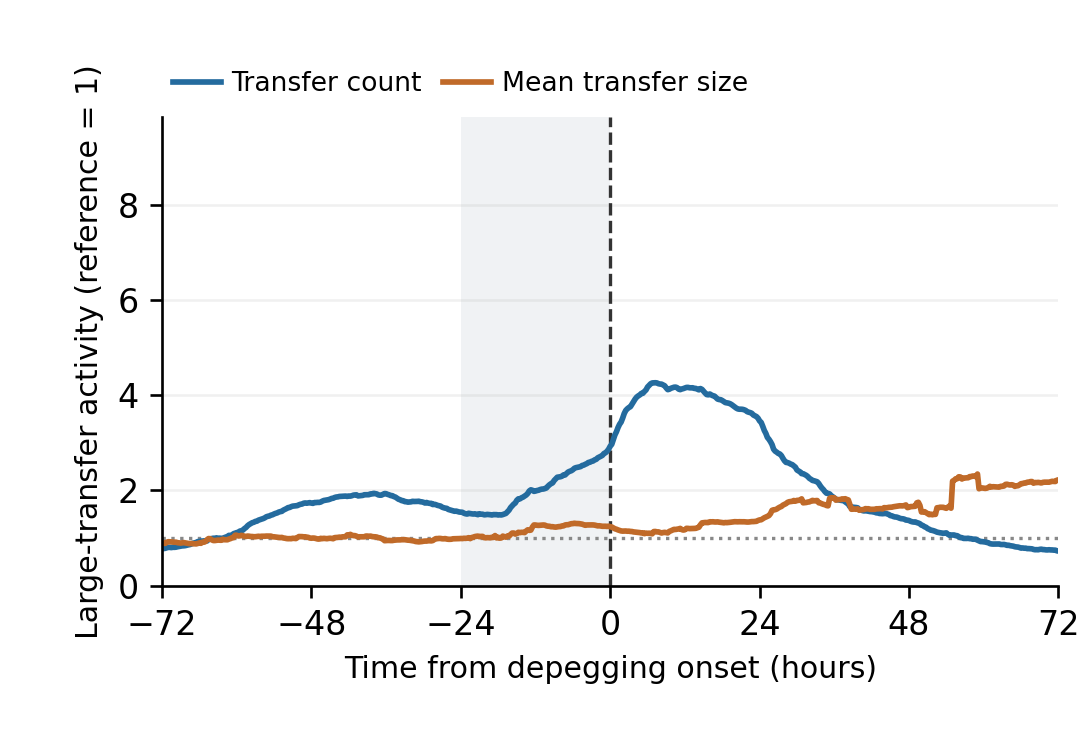}
    }\hfill
    \subfloat[USDC large-transfer activity.\label{fig:usdc_large}]{%
        \includegraphics[width=0.24\textwidth]{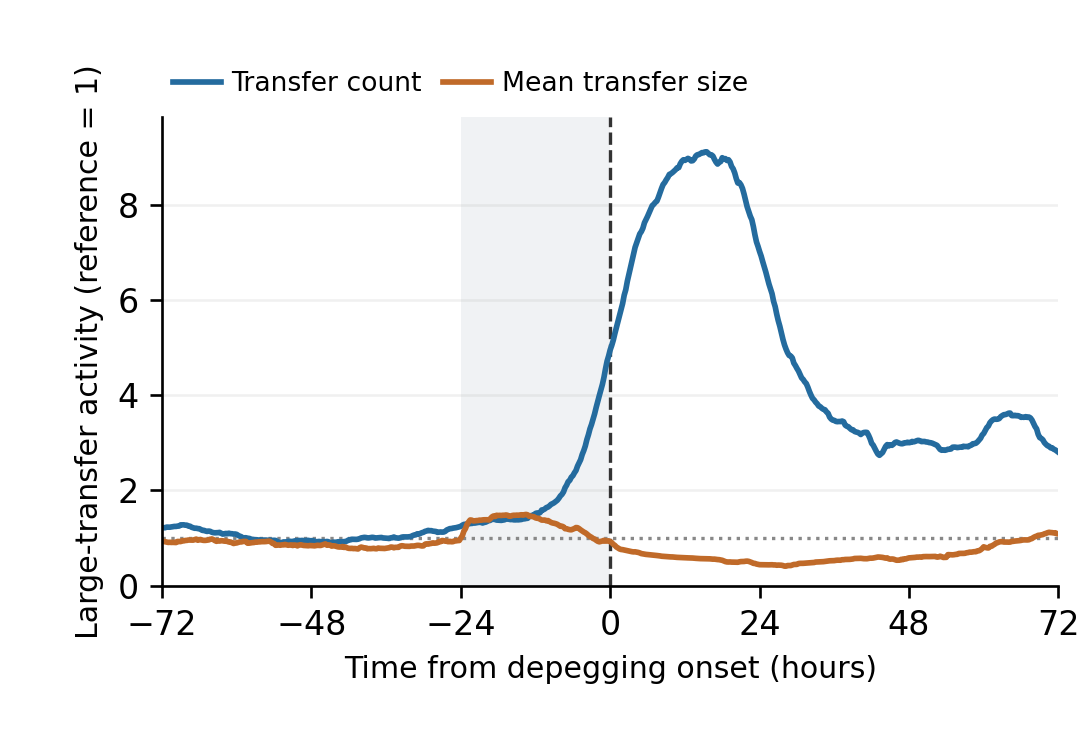}
    }

    \caption{Rolling 24-hour transfer activity normalized to a seven-day pre-event reference. Dashed lines denote depegging onset; shading denotes the final 24 hours before onset.}
    \label{fig:transfer_activity}
\end{figure*}

\begin{figure*}[!t]
    \centering
    \subfloat[USDT exchange net flows.\label{fig:usdt_exchange_flows}]{%
        \includegraphics[width=0.24\textwidth]{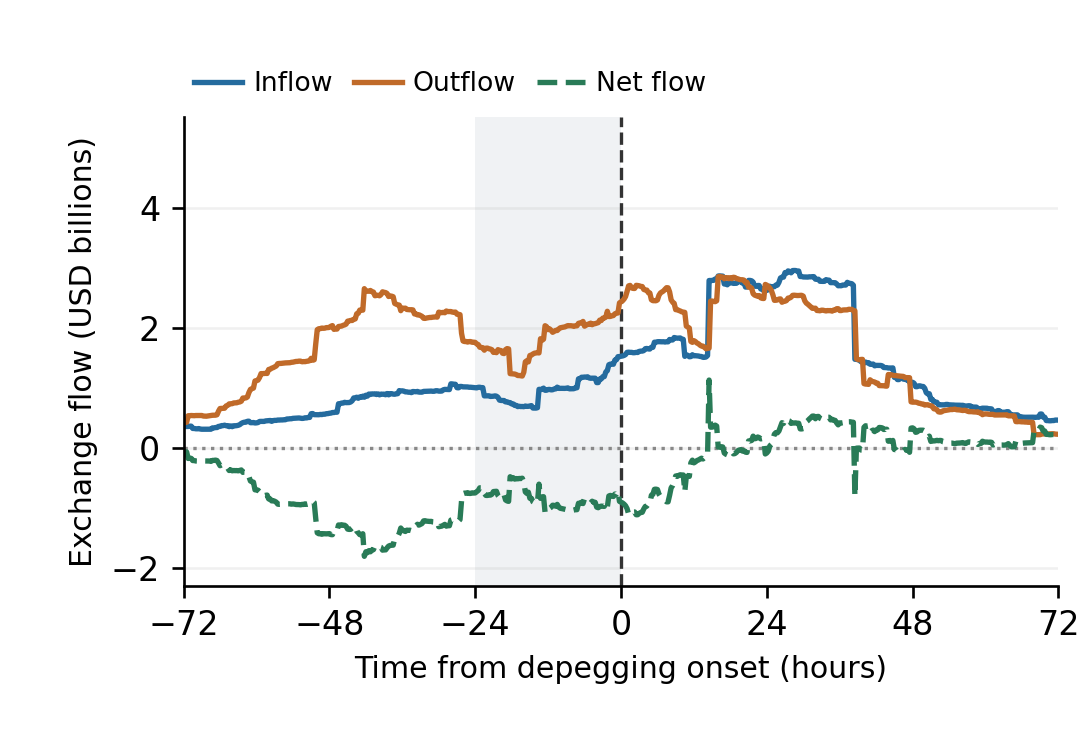}
    }\hfill
    \subfloat[USDC exchange net flows.\label{fig:usdc_exchange_flows}]{%
        \includegraphics[width=0.24\textwidth]{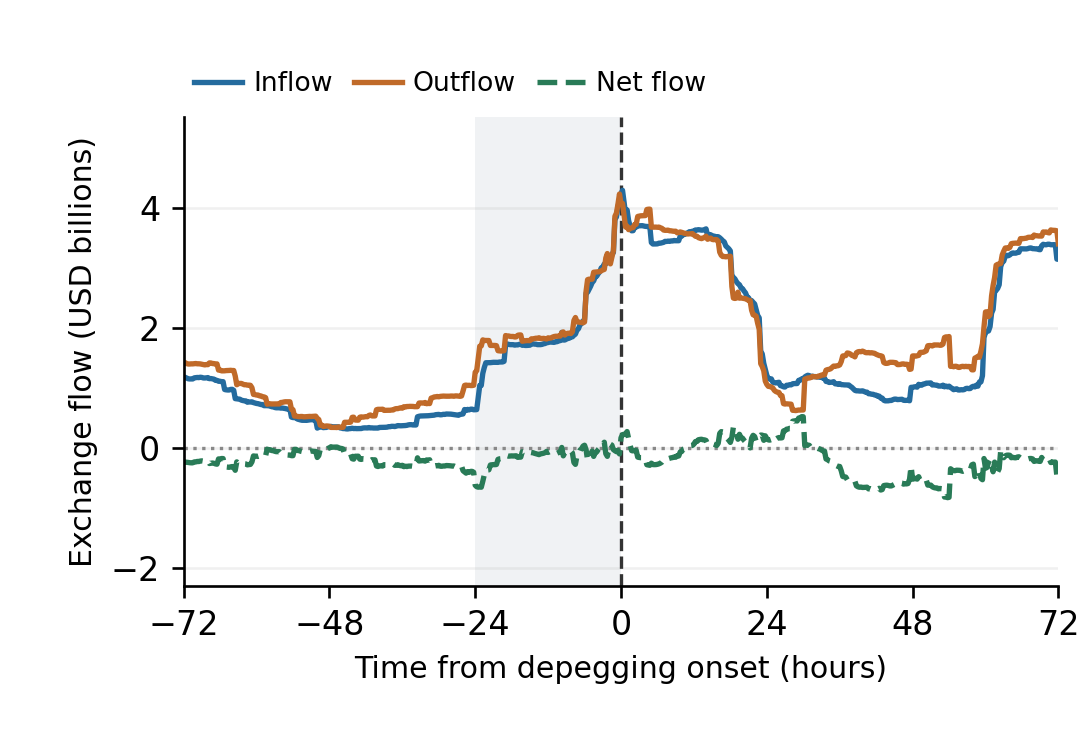}
    }\hfill
    \subfloat[USDT issuer net flows.\label{fig:usdt_issuer_flows}]{%
        \includegraphics[width=0.24\textwidth]{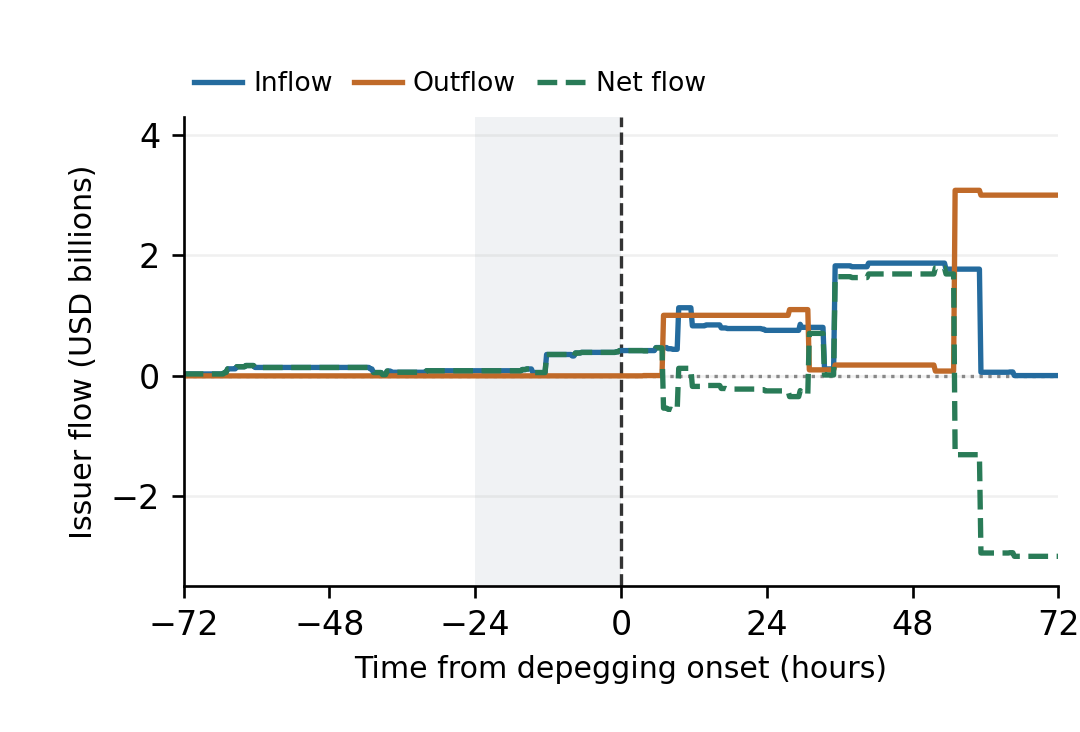}
    }\hfill
    \subfloat[USDC issuer net flows.\label{fig:usdc_issuer_flows}]{%
        \includegraphics[width=0.24\textwidth]{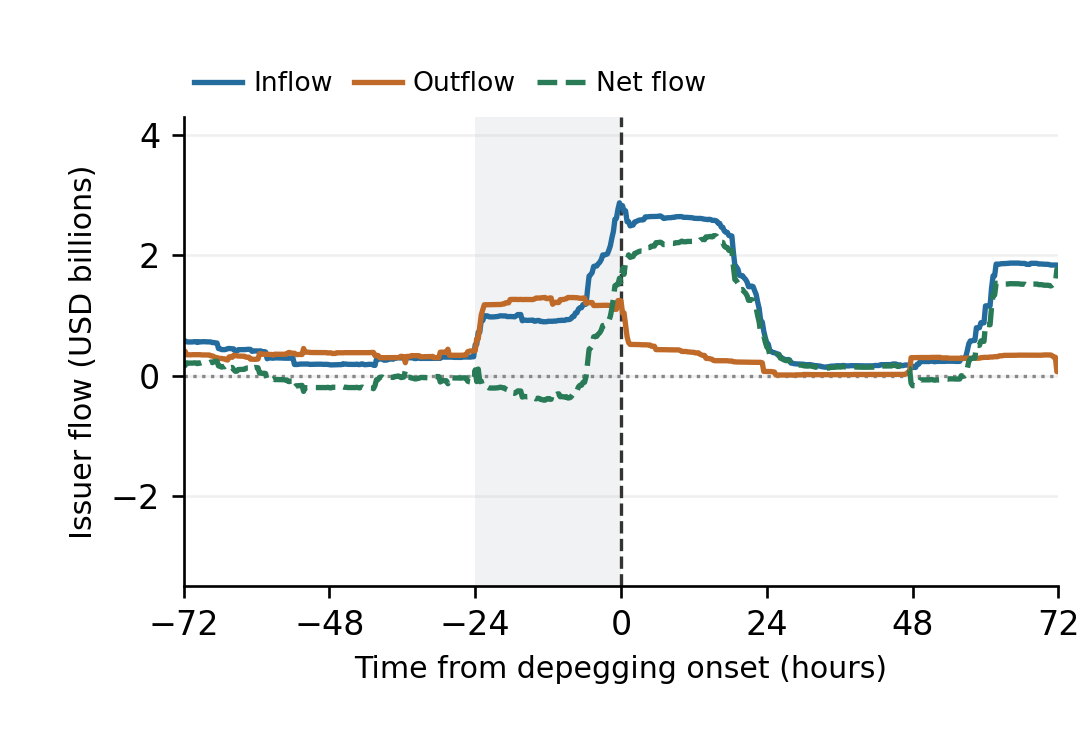}
    }

    \caption{Rolling 24-hour aggregate net flows at exchange and issuer endpoints. Positive values denote movement toward the endpoint. Onset and shading as in Fig.~\ref{fig:transfer_activity}.}
    \label{fig:directional_flows}
\end{figure*}

\noindent\textbf{Dataset and Event Setup.}
Our dataset comprises 45,996,223 retained ERC-20 transfer events for USDT and USDC on Ethereum from May 2022 to June 2023, including 26,614,851 USDT events and 19,381,372 USDC events. These counts are taken after applying the value thresholds in Section~\ref{subsec:preliminaries} and therefore equal $|\mathcal{X}|$. Each observation corresponds to an individual transfer log containing the sender and recipient addresses, token amount, and block timestamp. Because a blockchain transaction may emit multiple transfer logs, the reported counts refer to transfer events rather than unique transactions.

We examine USDT during the TerraUSD collapse in May 2022 and USDC following the Silicon Valley Bank failure in March 2023. Price data are obtained from the Coinbase exchange API~\cite{coinbase_exchange_api} at 15-minute granularity. USDT uses the direct USDT/USD closing price, while the USDC/USD closing price is reconstructed from time-aligned USDT/USD and USDT/USDC candles by dividing the former by the latter.

Following the definition in Section~\ref{subsec:measures}, the onset $\tau_d$ is the opening time of the first 15-minute candle that closes below USD~0.99. This is 05:45 UTC on 12 May 2022 for USDT and 03:00 UTC on 11 March 2023 for USDC.

\smallskip
\noindent\textbf{Evaluation Settings.}
We evaluate all measures every 15 minutes over trailing windows of length $\Delta=24$ hours. Each evaluation is compared with the previous $H=672$ evaluations of the same measure, covering seven days, and values above the $\alpha=0.99$ baseline quantile are identified as upper-tail anomalies. Event-level comparisons cover the 72 hours before and after each depegging onset.

Pre-onset evaluations are those with $\tau_d-24\,\text{h}\leq\tau<\tau_d$, giving 96 evaluations per episode. Outside-event evaluations satisfy $|\tau-\tau_d^{(e)}|>72$ hours for both onsets $e$ and have a complete baseline. The lead time of a measure is the interval from the start of its final uninterrupted run of anomalies before $\tau_d$ to $\tau_d$. Descriptive totals for the final 24 hours before onset refer to the single window $\mathcal{T}_{\tau_d}$.

We report anomaly lead times relative to the onset and compare anomaly frequencies before depegging with those outside the event windows. Sensitivity to the large-transfer threshold $\theta_L$ and the anomaly quantile $\alpha$ is examined in Section~\ref{sec:discussion}, while the 24-hour aggregation window and seven-day historical baseline are retained throughout the main analysis.

\subsection{Event-Based Comparison}

\noindent\textbf{Changes in Transfer Activity.}
Figure~\ref{fig:transfer_activity} compares rolling 24-hour activity against a seven-day reference period ending 24 hours before each depegging onset. In the final 24 hours before onset, exchange-related transfer counts reached 1.64 times the reference daily average for USDT and 3.62 times for USDC. Corresponding transfer volumes reached 2.71 and 4.63 times their reference levels, respectively, showing increased exchange activity in both episodes.

Large-value transfers exhibited a stronger increase in frequency. The number of transfers of at least USD~1 million reached 2.93 times the reference daily average for USDT and 4.96 times for USDC. Their mean size increased by 23.7\% for USDT but decreased by 7.5\% for USDC. 

\smallskip
\begin{findingbox}{1}
Large-transfer counts increased in both episodes, while their mean size increased for USDT and decreased for USDC. Increased large-transfer frequency was therefore the shared pre-depegging pattern.
\end{findingbox}

\begin{figure*}[!t]
    \centering
    \subfloat[USDT exchange.\label{fig:usdt_participant_exchange}]{%
        \includegraphics[width=0.24\textwidth]{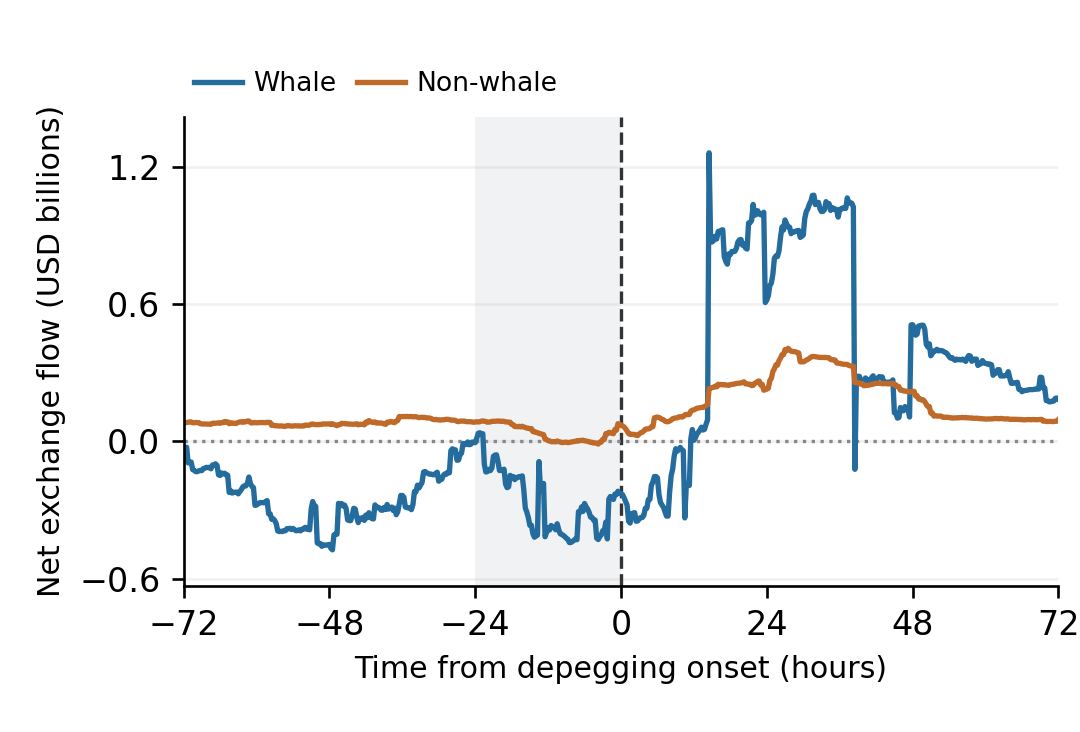}
    }\hfill
    \subfloat[USDC exchange.\label{fig:usdc_participant_exchange}]{%
        \includegraphics[width=0.24\textwidth]{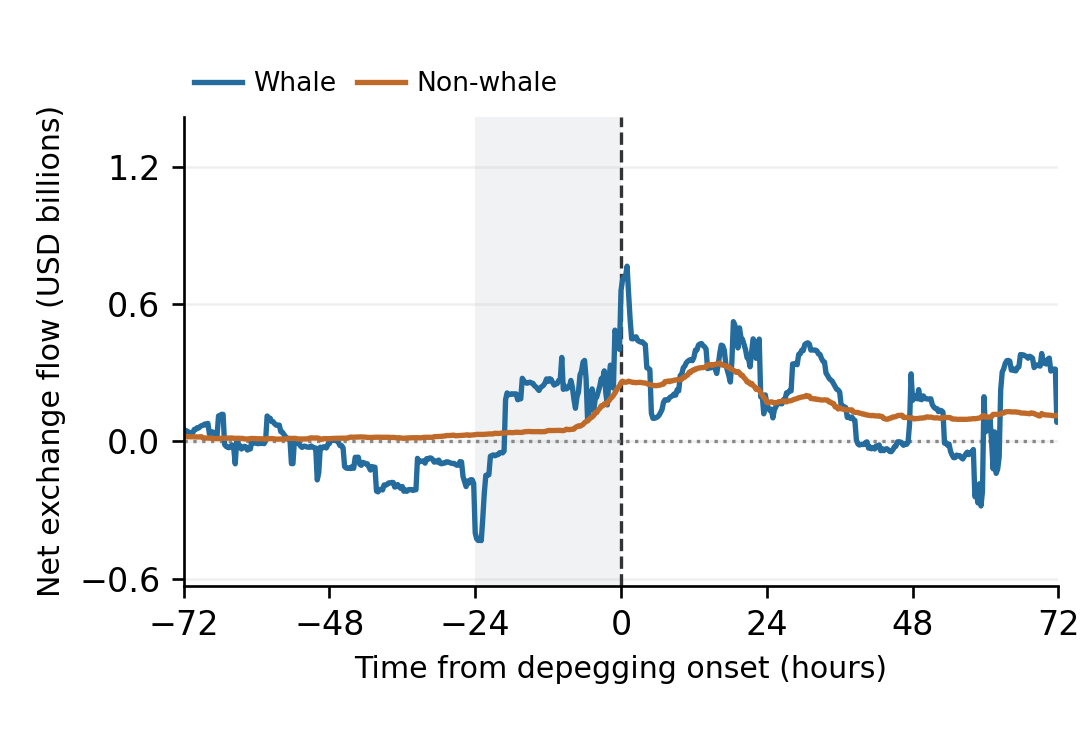}
    }\hfill
    \subfloat[USDT issuer.\label{fig:usdt_participant_issuer}]{%
        \includegraphics[width=0.24\textwidth]{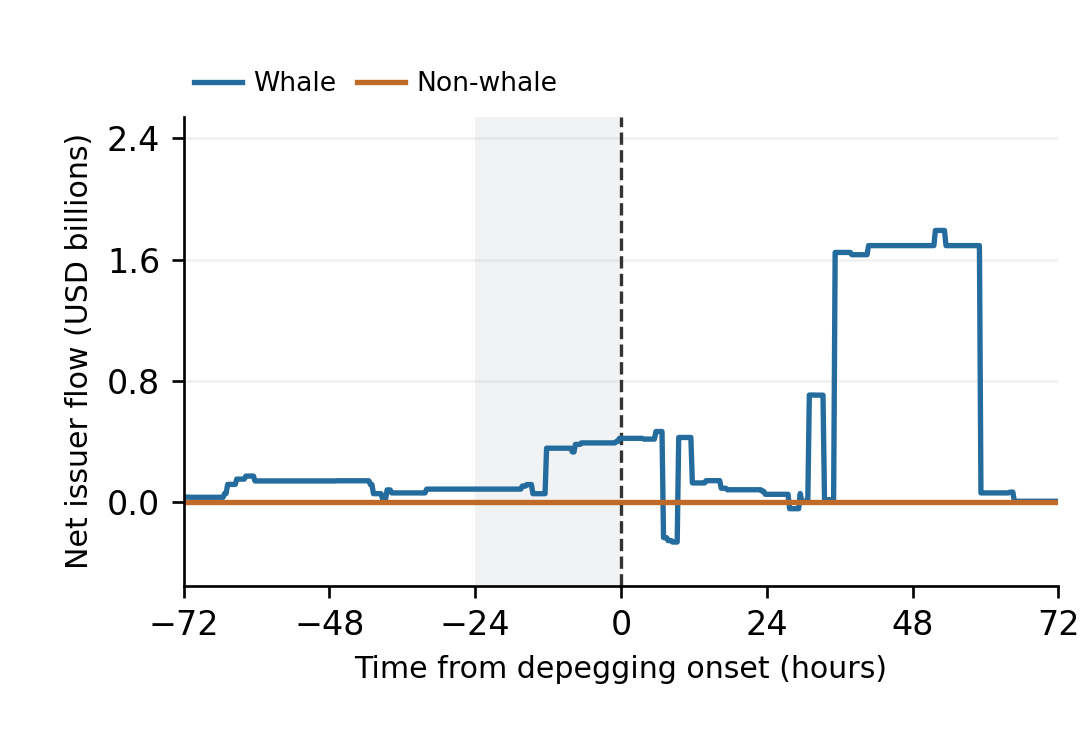}
    }\hfill
    \subfloat[USDC issuer.\label{fig:usdc_participant_issuer}]{%
        \includegraphics[width=0.24\textwidth]{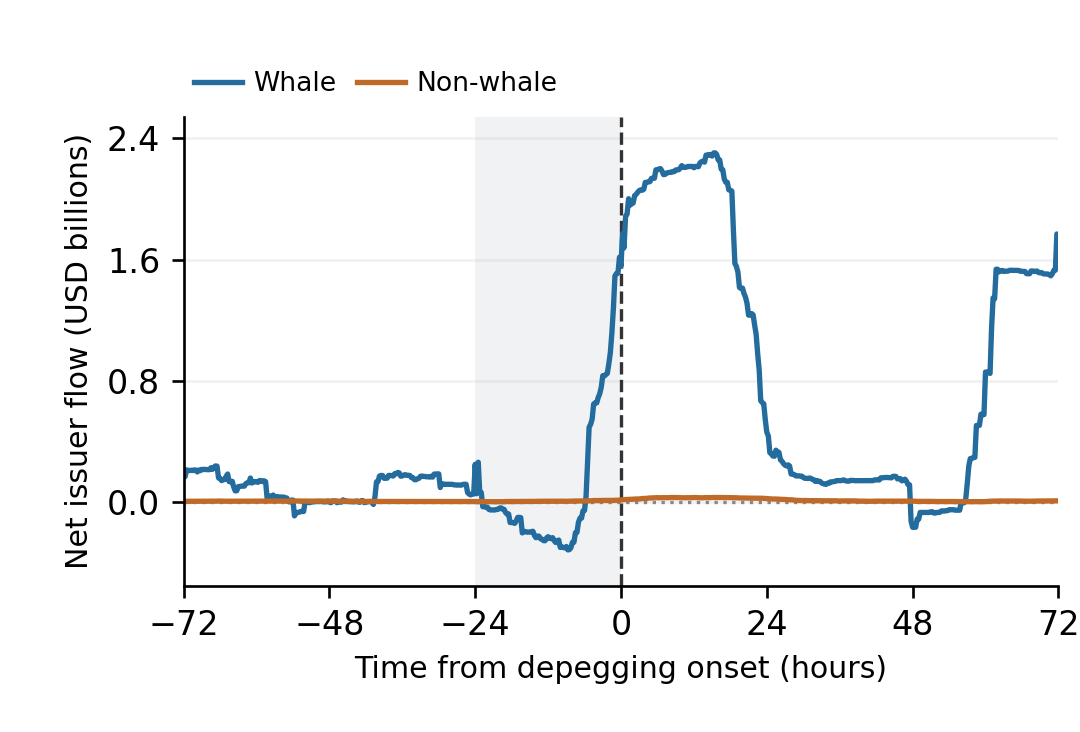}
    }

    \caption{Rolling 24-hour net flows by established participant
    group. Positive values indicate movement toward the endpoint.
    Onset and shading as in Fig.~\ref{fig:transfer_activity}.}
    \label{fig:participant_flows}
\end{figure*}

\begin{figure*}[!t]
    \centering
    \subfloat[USDT pre-onset.\label{fig:overlap_usdt_pre}]{%
        \includegraphics[width=0.24\textwidth]{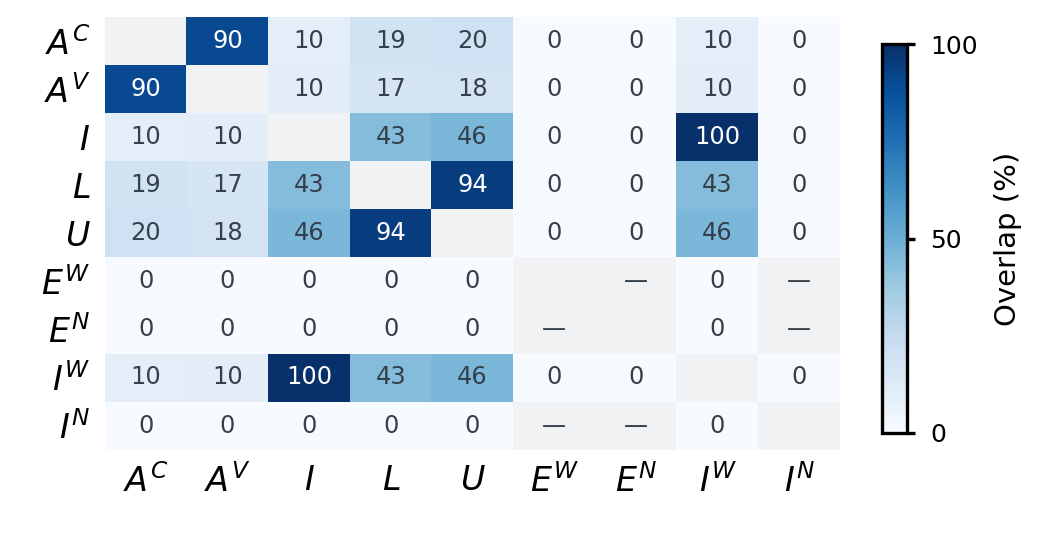}
    }\hfill
    \subfloat[USDC pre-onset.\label{fig:overlap_usdc_pre}]{%
        \includegraphics[width=0.24\textwidth]{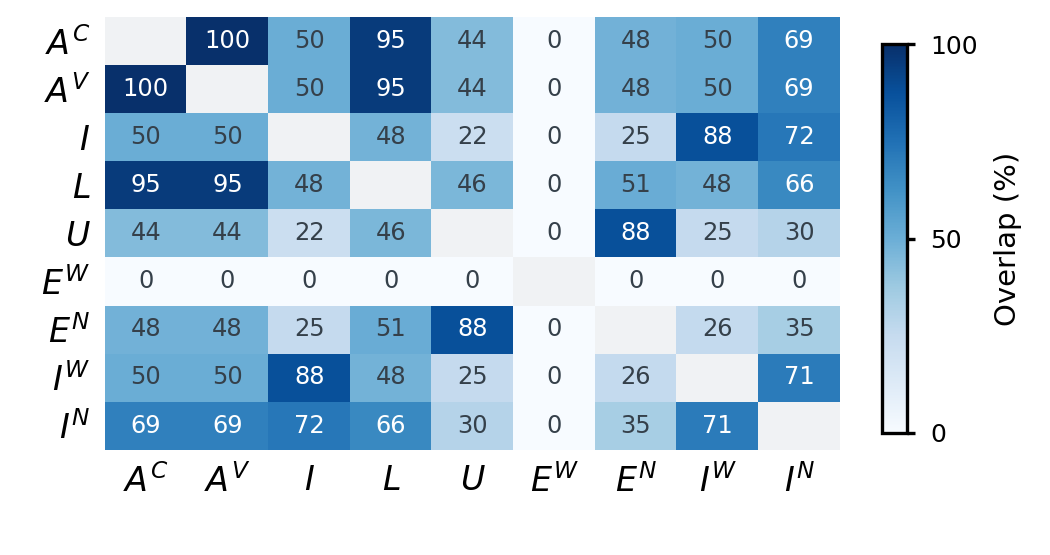}
    }\hfill
    \subfloat[USDT outside event windows.\label{fig:overlap_usdt_outside}]{%
        \includegraphics[width=0.24\textwidth]{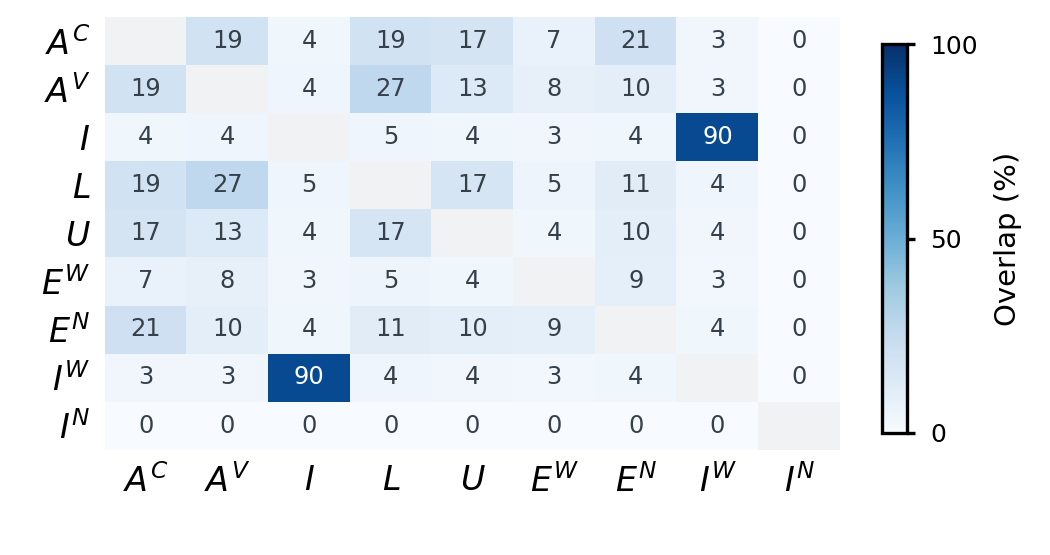}
    }\hfill
    \subfloat[USDC outside event windows.\label{fig:overlap_usdc_outside}]{%
        \includegraphics[width=0.24\textwidth]{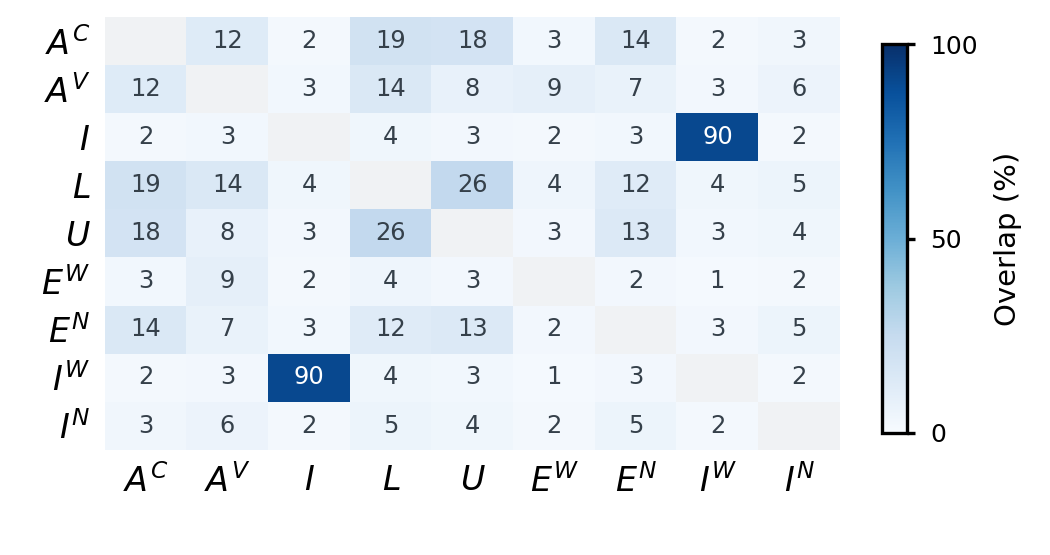}
    }

    \caption{Overlap of anomalous evaluations between measures (\%). Symbols follow Table~\ref{tab:notation}; diagonal entries are omitted, and dashes denote pairs without anomalies.}
    \label{fig:signal_overlap}
\end{figure*}

\smallskip
\noindent\textbf{Directional Flow Patterns.}
Figure~\ref{fig:directional_flows} shows that increased exchange activity was accompanied by different net flow directions. In the final 24 hours before onset, USDT exchange inflows totalled USD~1.52 billion, compared with outflows of USD~2.43 billion, yielding a net outflow of USD~906.5 million. USDC recorded inflows of USD~4.23 billion and outflows of USD~4.06 billion. Its net inflow of USD~165.1 million represented only 2.0\% of gross exchange activity, showing how substantial two-way transfers can offset each other in the aggregate net measure.

Issuer-directed flows were positive in both episodes over the same period. USDC issuer inflows reached USD~2.81 billion against outflows of USD~1.25 billion, producing a net inflow of USD~1.56 billion. USDT recorded a net issuer inflow of USD~419.7 million. 

\smallskip
\begin{findingbox}{2}
Heightened exchange activity accompanied opposite
net flow directions across the two episodes.
Net movement toward issuer addresses was common
to both, indicating that similar activity increases
can coexist with different patterns of fund movement.
\end{findingbox}

\smallskip
\noindent\textbf{Differences Across Participants.}
Figure~\ref{fig:participant_flows} reveals different exchange flow directions across participant groups. In the final 24 hours before USDT depegging, established non-whales transferred a net USD~71.3 million toward exchanges, while established whales received a net USD~229.3 million from exchanges. For USDC, established whales and non-whales transferred net USD~658.2 million and USD~255.4 million toward exchanges, respectively. Their combined net inflow of USD~913.6 million was largely offset by USD~748.4 million in net outflows outside the two established groups, leaving an aggregate net inflow of only USD~165.1 million. Of this offset, USD~745.2 million came from transfers in which an address moved at least USD~1 million for the first time.

Issuer-directed flows were concentrated among established whales.
Their net transfers toward USDC issuer addresses reached
USD~1.55 billion in the same pre-onset period, compared with
USD~13.4 million from non-whales. For USDT, the observed
issuer-directed flow was also concentrated among addresses
classified as established whales, which transferred a net
USD~420.0 million toward issuer addresses.

\smallskip
\begin{findingbox}{3}
Role-based decomposition reveals substantial offsetting fund movements concealed by aggregate exchange net flows. Before USDC depegging, USD~913.6 million in net inflows from established participants were largely offset by USD~748.4 million in net outflows outside these groups, predominantly from first-time large transfers. Across both episodes, issuer-directed net inflows were dominated by established whales.
\end{findingbox}

\subsection{Pre-Depegging Anomaly Analysis}
\label{sec:pre_depegging_anomalies}

\begin{figure}[!t]
    \centering
    \includegraphics[width=0.50\textwidth]{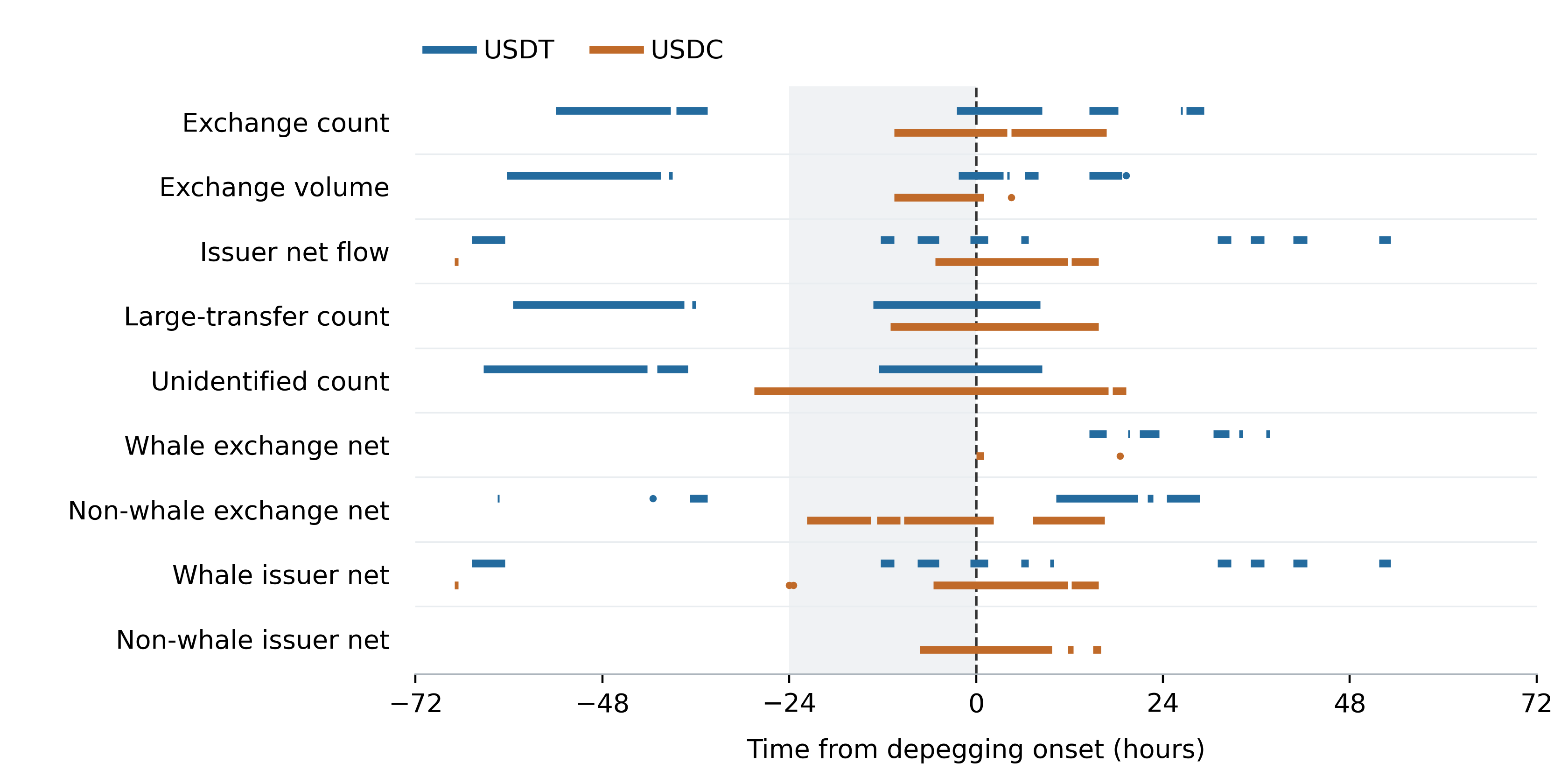}
    \caption{Timing of 99th-percentile exceedances relative to depegging onset. Bars denote consecutive exceedances and dots denote isolated exceedances. Onset and shading as in Fig.~\ref{fig:transfer_activity}.}
    \label{fig:anomaly_timing}
\end{figure}

\noindent\textbf{Timing of On-Chain Anomalies.}
Figure~\ref{fig:anomaly_timing} marks observations whose rolling
24-hour values exceed the 99th percentile of the preceding
seven days. USDT exhibited intermittent anomalies more than
two days before depegging. The final uninterrupted episodes
extending to onset began 13.25 hours beforehand for large-transfer
counts and 12.50 hours beforehand for unidentified-transfer counts.
Exchange counts and volumes remained above their thresholds
from 2.50 and 2.25 hours before onset, respectively.

For USDC, unidentified-transfer counts remained above threshold
from 28.50 hours before onset, followed by large-transfer counts
at 11.00 hours and both exchange activity measures at 10.50 hours.
Non-whale-to-exchange net flows first exceeded their threshold
21.75 hours before onset, with interruptions before the final
continuous episode began at 9.25 hours. Whale-to-issuer net flows
remained above threshold from 5.50 hours before onset, closely
followed by aggregate issuer net flows at 5.25 hours.
Whale-to-exchange net flows showed no pre-onset exceedance within
the 72-hour window in either episode. 

\smallskip
\begin{findingbox}{4}
The final uninterrupted runs of large-transfer and unidentified-transfer count anomalies began earlier than those of exchange activity in both episodes. In USDC, non-whale-to-exchange net flow anomalies also preceded whale-to-issuer anomalies, revealing a participant-specific timing difference.
\end{findingbox}

\smallskip
\noindent\textbf{Anomalies Outside Event Periods.}
We compare anomaly frequencies in the final 24 hours before each
onset with those outside the 72-hour windows on either side of
both selected onsets. After baseline warm-up, the outside-event
sample contains 36,191 eligible evaluations per stablecoin.
Table~\ref{tab:anomaly_rates} shows that large-transfer count
anomalies were substantially more frequent before both events:
55.21\% versus 4.48\% for USDT and 45.83\% versus 4.56\% for USDC.
Unidentified-transfer count anomalies showed a similar
concentration, reaching 52.08\% versus 5.23\% for USDT
and 100.00\% versus 5.40\% for USDC.
Across these two measures, pre-onset anomaly frequencies
were approximately 10--19 times their outside-event levels.

Participant-specific measures differed across the episodes.
USDC non-whale-to-exchange net flow anomalies occurred in 87.50\%
of pre-onset evaluations, compared with 3.98\% outside the event
windows; USDT recorded no such anomalies in its final 24 hours.
Whale-to-issuer net flow anomalies were more concentrated before
both events, with frequencies of 23.96\% versus 1.22\% for USDT
and 25.00\% versus 3.29\% for USDC. Whale-to-exchange net flow
anomalies, however, were absent from both pre-onset periods,
despite occurring in 3.73\% and 3.00\% of outside-event
evaluations, respectively.

\smallskip
\begin{findingbox}{5}
Large-transfer and unidentified-transfer count anomalies occurred approximately 10--19 times as frequently before onset as outside event windows in both episodes, revealing a shared concentration of abnormal transfer activity before depegging.
\end{findingbox}

\smallskip
\noindent\textbf{Overlap Between Signals.}
We measure pairwise overlap using the Jaccard
index~\cite{jaccard1912}: the proportion of evaluations
with both signals anomalous among those with at least
one anomalous signal. The comparison periods are identical
to those in Table~\ref{tab:anomaly_rates}.
Figure~\ref{fig:signal_overlap} shows that aggregate issuer
net flow and whale-to-issuer net flow had consistently high
overlap: 100.00\% before USDT depegging and 87.50\% before
USDC depegging, with approximately 90\% overlap outside
the event windows for both coins. These measures therefore
captured largely the same anomalous observations.

Other overlaps depended more strongly on the episode.
Exchange count and volume anomalies overlapped by 90.00\%
for USDT and 100.00\% for USDC before onset, but only
19.19\% and 12.15\% outside the event windows.
Large-transfer and exchange count anomalies overlapped
by 95.45\% before USDC depegging, compared with 18.87\%
before USDT depegging, consistent with their different
activation times in Figure~\ref{fig:anomaly_timing}.
Large-transfer and unidentified-transfer counts also
differed across episodes, with pre-onset overlaps of
94.34\% for USDT and 45.83\% for USDC.

\smallskip
\begin{findingbox}{6}
Aggregate issuer and whale-to-issuer anomalies showed substantial overlap in both episodes, indicating redundancy between these signals. In contrast, the overlap between large-transfer and exchange-count anomalies differed sharply across USDT and USDC, revealing episode-specific patterns of anomalous activity.
\end{findingbox}

\begin{table}[!t]
    \centering
    \caption{Anomaly frequencies before onset and outside event windows.}
    \label{tab:anomaly_rates}
    \scriptsize
    \setlength{\tabcolsep}{8pt}
    \renewcommand{\arraystretch}{1.20}
    \begin{tabular}{@{}lrrrr@{}}
        \toprule
        & \multicolumn{2}{c}{USDT}
        & \multicolumn{2}{c}{USDC} \\
        \cmidrule(lr){2-3}
        \cmidrule(lr){4-5}
        Measure
        & Pre-onset & Outside
        & Pre-onset & Outside \\
        \midrule
        Exchange count                 & 10.42\% & 5.61\% & 43.75\%  & 4.88\% \\
        Exchange volume                &  9.38\% & 3.88\% & 43.75\%  & 4.58\% \\
        Issuer net flow                & 23.96\% & 1.28\% & 21.88\%  & 3.29\% \\
        Large-transfer count           & 55.21\% & 4.48\% & 45.83\%  & 4.56\% \\
        Unidentified-transfer count    & 52.08\% & 5.23\% & 100.00\% & 5.40\% \\
        \midrule
        Whale-to-exchange net flow     &  0.00\% & 3.73\% &  0.00\%  & 3.00\% \\
        Non-whale-to-exchange net flow &  0.00\% & 4.22\% & 87.50\%  & 3.98\% \\
        Whale-to-issuer net flow       & 23.96\% & 1.22\% & 25.00\%  & 3.29\% \\
        Non-whale-to-issuer net flow   &  0.00\% & 0.00\% & 30.21\%  & 3.39\% \\
        \bottomrule
    \end{tabular}

    \vspace{0.4em}
    \begin{minipage}{\columnwidth}
        \scriptsize
    Pre-onset: final 24 hours before onset. Outside: excluding the 72 hours on either side of both onsets.
    \end{minipage}
\end{table}

\section{Discussion}
\label{sec:discussion}

The preceding analysis reveals shared increases
in on-chain activity but different fund flow
patterns across the two episodes. We next
examine the sensitivity of these findings to
measurement thresholds before discussing
their implications and limitations.

\subsection{Sensitivity Analysis}
\begin{figure*}[!t]
    \centering
    \subfloat[USDT large-transfer threshold.
        \label{fig:large_threshold_usdt}]{%
        \includegraphics[width=0.24\textwidth]
        {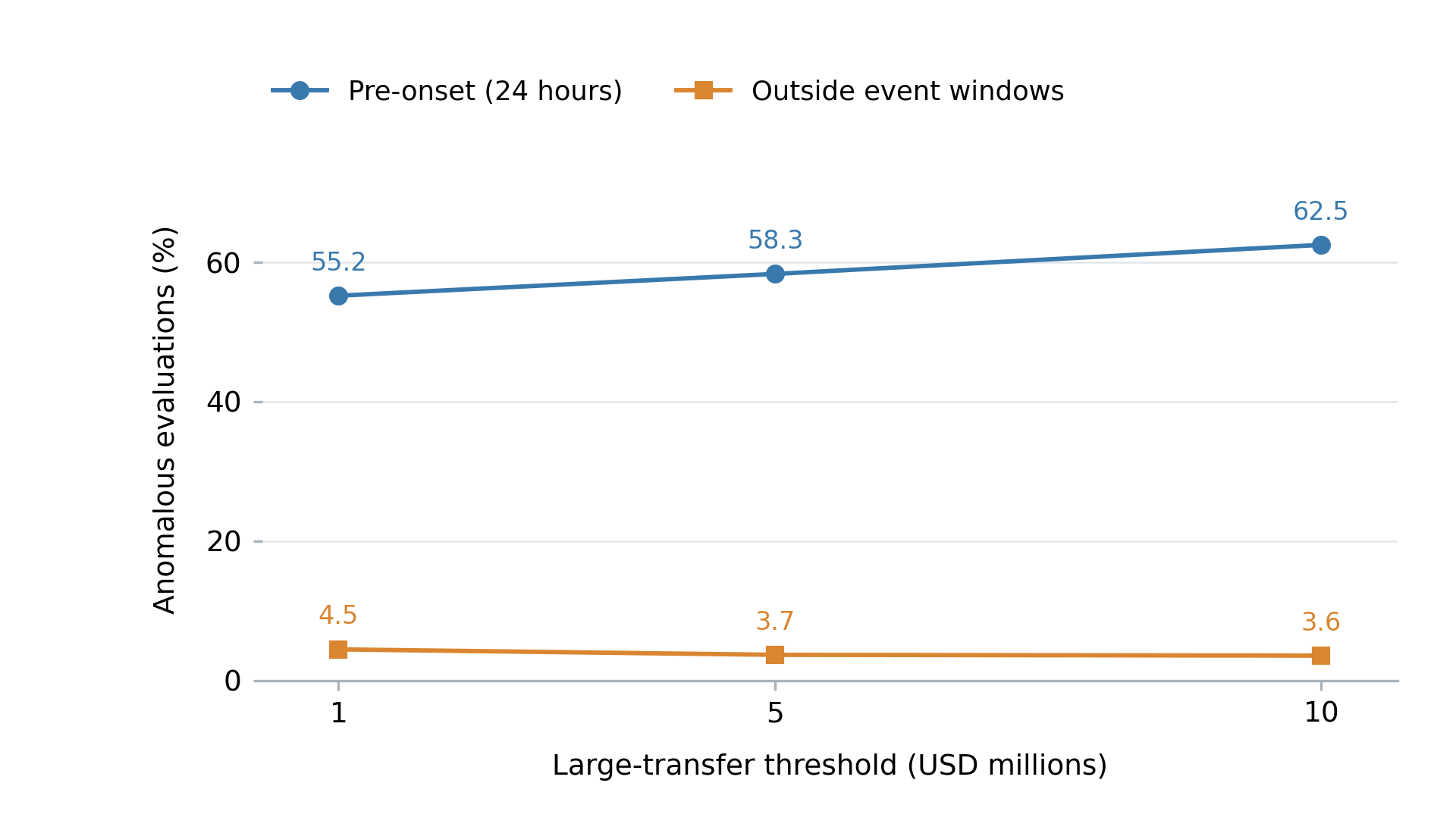}
    }
    \hfill
    \subfloat[USDC large-transfer threshold.
        \label{fig:large_threshold_usdc}]{%
        \includegraphics[width=0.24\textwidth]
        {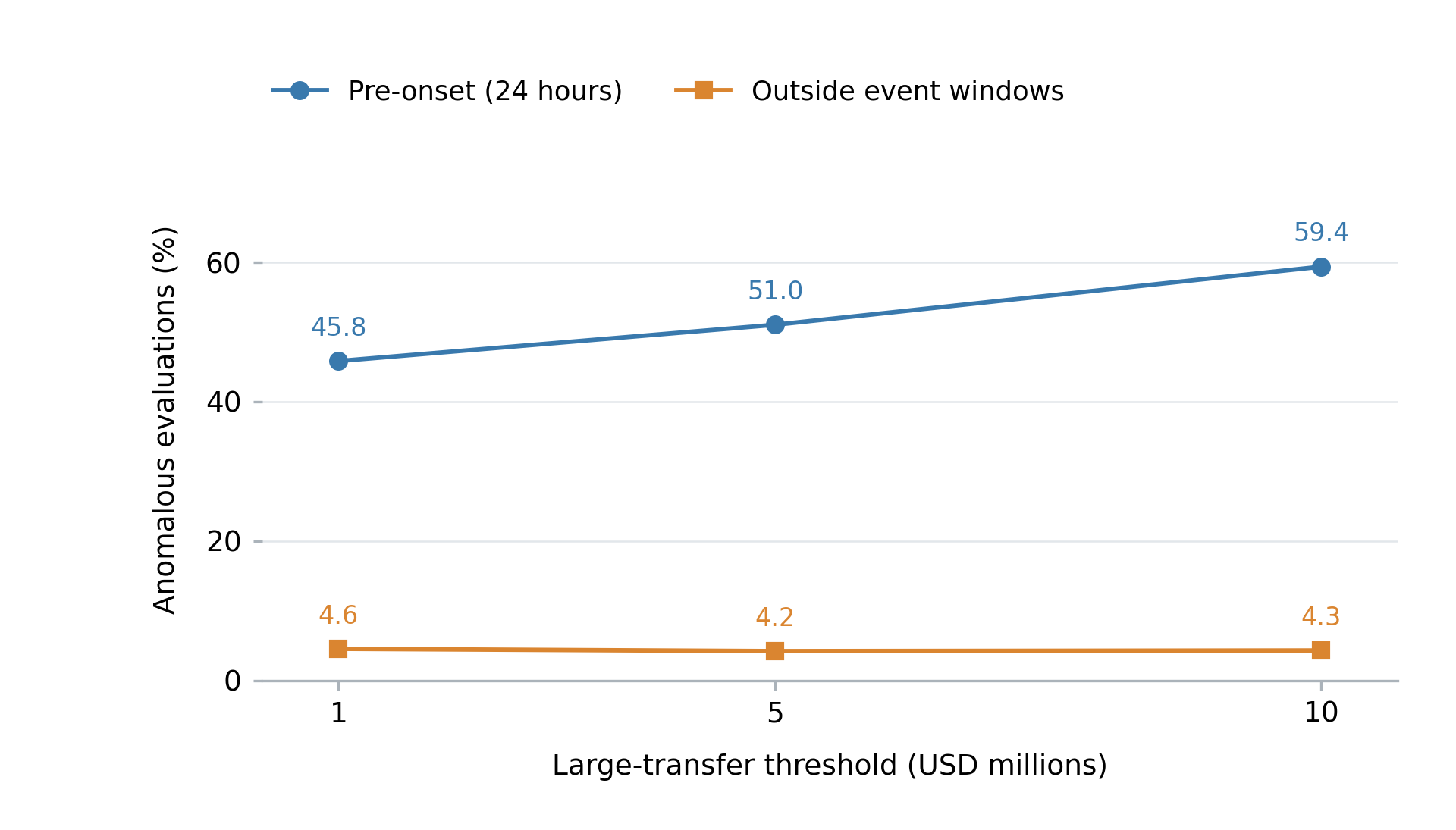}
    }
    \hfill
    \subfloat[USDT anomaly percentile.
        \label{fig:quantile_usdt}]{%
        \includegraphics[width=0.24\textwidth]
        {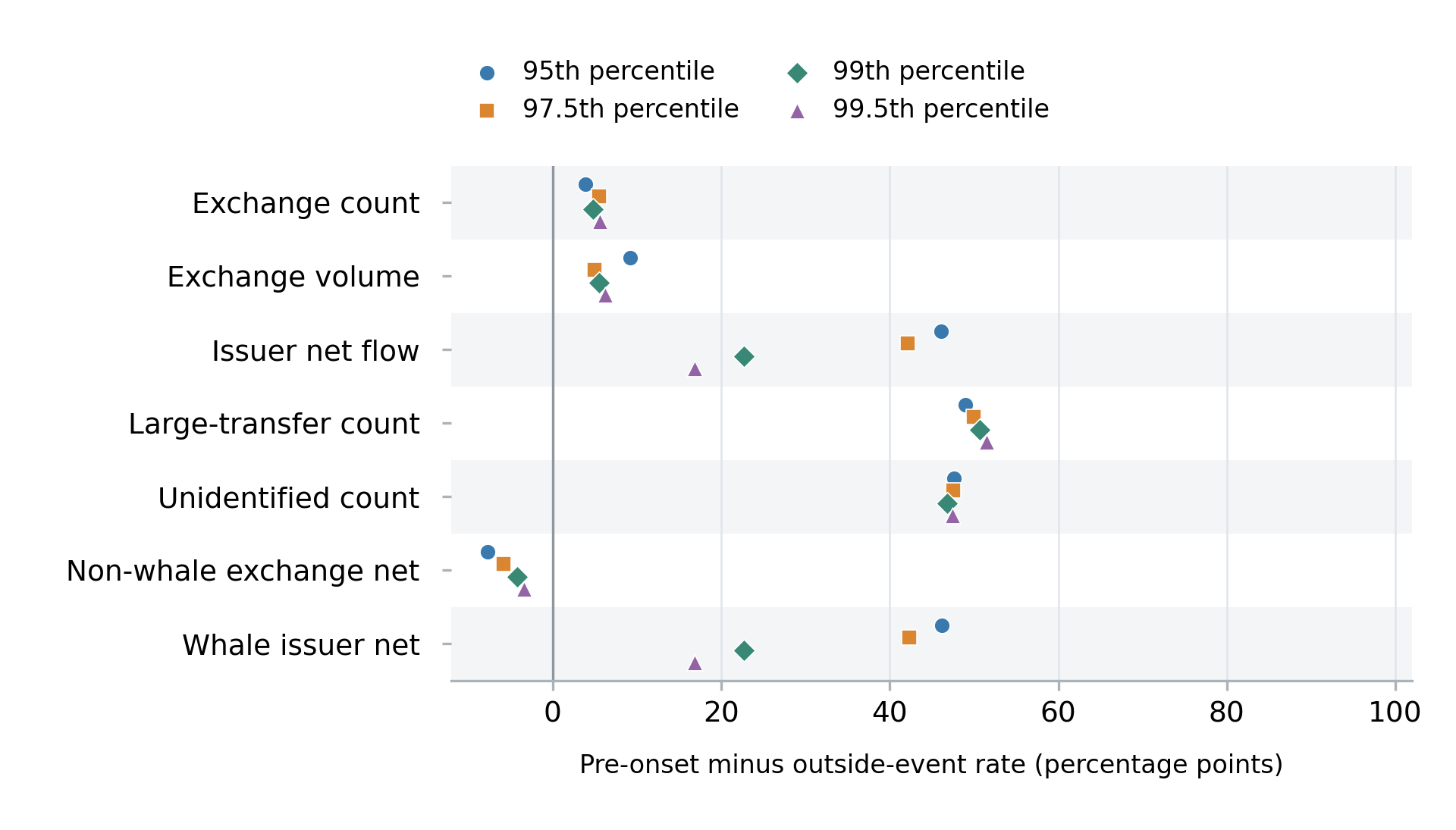}
    }
    \hfill
    \subfloat[USDC anomaly percentile.
        \label{fig:quantile_usdc}]{%
        \includegraphics[width=0.24\textwidth]
        {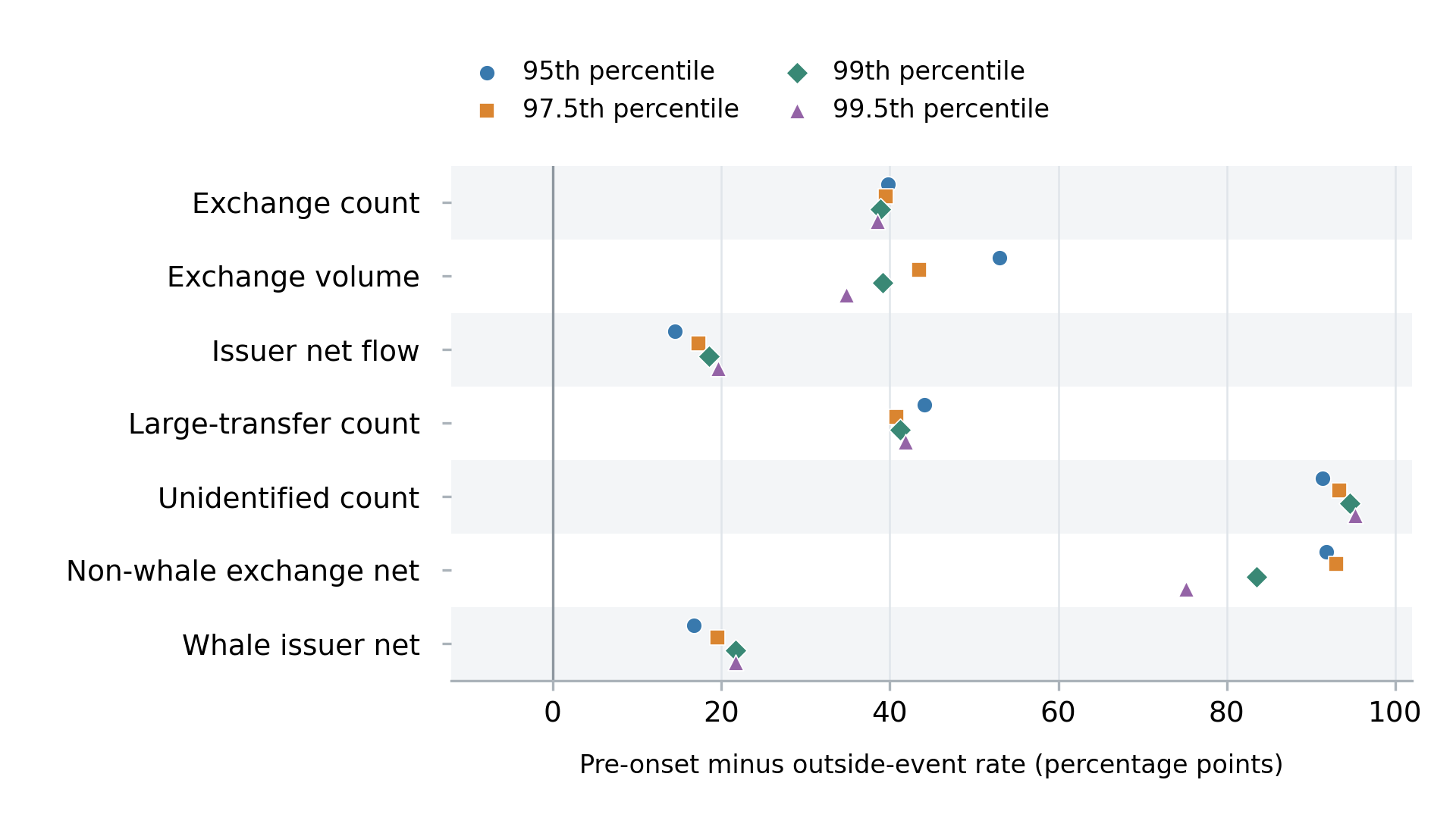}
    }
    \caption{Sensitivity to the large-transfer and anomaly thresholds. Panels (a)--(b) show large-transfer count anomaly frequencies; panels (c)--(d) show pre-onset minus outside-event frequencies in percentage points.}
    \label{fig:threshold_sensitivity}
\end{figure*}

The main signals depend on two settings: the amount at which a transfer is considered large and the percentile at which an observation is considered anomalous. We vary both to assess the robustness of the findings to these settings.

\smallskip
\noindent\textbf{Large-Transfer Threshold.}
We vary the large-transfer threshold $\theta_L$ from USD~1 million
to USD~5 million and USD~10 million, keeping the whale
threshold $\theta_W$ at USD~1 million and retaining the
24-hour rolling window, seven-day historical baseline
and 99th-percentile anomaly threshold.
Figure~\ref{fig:threshold_sensitivity}(a)--(b) compares
anomaly frequencies in the final 24 hours before onset
with those outside the event windows defined in
Section~\ref{sec:pre_depegging_anomalies}.

For USDT, the pre-onset anomaly frequency increased
from 55.21\% at USD~1 million to 62.50\% at
USD~10 million, while the outside-event frequency
decreased from 4.48\% to 3.58\%.
USDC showed the same increase in pre-onset frequency,
from 45.83\% to 59.38\%, with outside-event frequencies
remaining between 4.23\% and 4.56\%.
The concentration of large-transfer anomalies before
both events therefore persists across all three
amount thresholds.

\smallskip
\noindent\textbf{Anomaly Threshold.}
We next vary the anomaly quantile $\alpha$ across
the 95th, 97.5th, 99th and 99.5th percentiles, retaining
the original temporal settings and USD~1 million
large-transfer threshold.
Figure~\ref{fig:threshold_sensitivity}(c)--(d) reports the
difference between pre-onset and outside-event anomaly
frequencies in percentage points.

Large-transfer counts and unidentified-transfer counts
exhibited higher pre-onset frequencies under every
tested percentile in both episodes.
The difference for large-transfer counts ranged from
48.96 to 51.47 percentage points for USDT and from
40.76 to 44.09 percentage points for USDC.
The participant-specific contrast also persisted:
USDC non-whale-to-exchange net flow anomalies occurred
in 78.13\%--100.00\% of pre-onset evaluations,
compared with 2.95\%--8.23\% outside event windows.
USDT recorded no pre-onset anomaly in this measure
under any tested percentile.

Issuer-related frequencies were more sensitive to
the threshold in the USDT episode.
Both aggregate issuer net flow and whale-to-issuer net
flow had pre-onset anomaly frequencies ranging from
17.71\% to 51.04\%.
Their pre-onset frequencies nevertheless exceeded
their outside-event frequencies throughout.
Thus, the concentration of anomalies before the
selected events persists across the tested thresholds,
although its magnitude varies substantially for
some measures.

Overall, the pre-onset concentration of large-transfer anomalies holds across all tested amount thresholds, and that of large-transfer and unidentified-transfer anomalies holds across all tested percentiles. The qualitative findings therefore remain consistent within the tested ranges, although the magnitude of issuer-related frequencies varies with the percentile.

\subsection{Implications}

\noindent\textbf{Flow Interpretation.}
Before USDC depegging, exchange transfer volume reached 4.63 times its reference level, yet the aggregate net inflow amounted to only 2.0\% of gross activity. Role-based decomposition further reveals that established participants generated USD~913.6 million in net exchange inflows, largely offset by USD~748.4 million in net outflows outside these groups. Of this offset, USD~745.2 million came from transfers in which an address moved at least USD~1 million for the first time. 

This shows how aggregate net flows can conceal substantial two-way activity and opposing movements across participant groups. Across both episodes, issuer-directed net inflows were concentrated among established whales, identifying the principal contributors to aggregate issuer movements.

\smallskip
\noindent\textbf{Monitoring Design.}
Large-transfer and unidentified-transfer count anomalies provide common indicators of heightened activity before both depegging events. Participant-specific flows offer further insight into the distribution of this activity. In USDC, non-whale-to-exchange anomalies emerged earlier than whale-to-issuer anomalies, revealing differences in the timing of participant-specific activity. Aggregate issuer and whale-to-issuer anomalies, however, largely coincided in both episodes, while overlap among other measures varied across events. These findings suggest accounting for signal redundancy when interpreting concurrent anomalies in stablecoin stress monitoring.

\subsection{Limitations and Future Work}

Our analysis has two primary limitations:
\begin{itemize}
    \item \emph{Address history.} The available
    history differs between episodes, with
    approximately 11 days before USDT depegging
    and ten months before USDC depegging.
    Earlier large transfers may be missing,
    affecting participant classification and
    cross-event comparisons.

    \item \emph{Attribution and chain coverage.}
    Our analysis relies on known exchange and
    issuer addresses and covers Ethereum only.
    Transfers involving unlabeled addresses
    may remain unidentified, while activity
    on other chains is not captured.
    The issuer set contains one Tether and
    one Circle address, so flows through other
    issuer-controlled addresses are not
    attributed to issuers.
\end{itemize}

Future work will extend address histories and
compare participant behavior using matched
lookback periods. We also plan to improve
address attribution, incorporate cross-chain
transfers, and examine additional stablecoins
and depegging events. Including periods of
heightened activity without depegging will
help distinguish patterns associated with
developing stablecoin stress from broader
market activity.

\section{Conclusion}
\label{sec:conclusion}
This paper presents a role-aware framework for analyzing on-chain fund flows across participant groups and exchange or issuer endpoints before stablecoin depegging. Across the USDT and USDC episodes, heightened transfer activity preceded price dislocation, while aggregate net flows concealed offsetting movements across participant groups. Established whales dominated issuer-directed net inflows, with their anomalies largely overlapping aggregate issuer signals. These findings demonstrate the value of combining activity measures with participant-level flow analysis for more interpretable stablecoin stress monitoring.

\bibliographystyle{IEEEtran}
\bibliography{references}

@inproceedings{moin2020sok,
  author       = {Moin, Amani and Sekniqi, Kevin and Sirer, Emin G{\"u}n},
  title        = {{SoK}: A Classification Framework for Stablecoin Designs},
  booktitle    = {Financial Cryptography and Data Security (FC)},
  pages        = {174--197},
  publisher    = {Springer},
  year         = {2020},
  doi          = {10.1007/978-3-030-51280-4_11}
}

@article{clark2020demystifying,
  author       = {Clark, Jeremy and Demirag, Didem and Moosavi, Seyedehmahsa},
  title        = {Demystifying Stablecoins: Cryptography Meets Monetary Policy},
  journal      = {Queue},
  number       = {1},
  volume       = {18},
  pages        = {39--60},
  year         = {2020},
  doi          = {10.1145/3387945.3388781}
}

@article{klagesmundt2021instability,
  author       = {Klages-Mundt, Ariah and Minca, Andreea},
  title        = {({I}n){S}tability for the Blockchain: Deleveraging Spirals and Stablecoin Attacks},
  journal      = {Cryptoeconomic Systems},
  number       = {2},
  volume       = {1},
  year         = {2021},
  doi          = {10.21428/58320208.e46b7b81},
  url          = {https://cryptoeconomicsystems.pubpub.org/pub/klages-mundt-blockchain-instability}
}

@inproceedings{klagesmundt2020stablecoins,
  author       = {Klages-Mundt, Ariah and Harz, Dominik and Gudgeon, Lewis and Liu, Jun-You and Minca, Andreea},
  title        = {Stablecoins 2.0: Economic Foundations and Risk-Based Models},
  booktitle    = {Proceedings of the 2nd ACM Conference on Advances in Financial Technologies (AFT)},
  pages        = {59--79},
  year         = {2020},
  doi          = {10.1145/3419614.3423261}
}

@inproceedings{potter2024drives,
  author       = {Potter, Yujin and Pongmala, Kornrapat and Qin, Kaihua and Klages-Mundt, Ariah and Jovanovic, Philipp and Parlour, Christine A. and Gervais, Arthur and Song, Dawn},
  title        = {What Drives the ({I}n)stability of a Stablecoin?},
  booktitle    = {IEEE International Conference on Blockchain and Cryptocurrency (ICBC)},
  pages        = {316--324},
  year         = {2024},
  doi          = {10.1109/ICBC59979.2024.10634419}
}

@article{ling2025sok,
  author       = {Ling, Shengchen and Du, Yuefeng and Zhou, Yajin and Wu, Lei and Wang, Cong and Jia, Xiaohua and Yan, Houmin},
  title        = {{SoK}: Stablecoin Designs, Risks, and the Stablecoin {LEGO}},
  journal      = {arXiv preprint arXiv:2506.17622},
  year         = {2025}
}

@article{lyons2023keeps,
  author       = {Lyons, Richard K. and Viswanath-Natraj, Ganesh},
  title        = {What Keeps Stablecoins Stable?},
  journal      = {Journal of International Money and Finance},
  volume       = {131},
  pages        = {102777},
  year         = {2023},
  doi          = {10.1016/j.jimonfin.2022.102777}
}

@article{liu2023anatomy,
  author       = {Liu, Jiageng and Makarov, Igor and Schoar, Antoinette},
  title        = {Anatomy of a Run: The {Terra Luna} Crash},
  journal      = {Journal of Financial Economics},
  volume       = {184},
  pages        = {104359},
  year         = {2026},
  doi          = {10.1016/j.jfineco.2026.104359}
}

@techreport{uhlig2022lunatic,
  author       = {Uhlig, Harald},
  title        = {A {Luna}-tic Stablecoin Crash},
  institution  = {National Bureau of Economic Research},
  type         = {NBER Working Paper},
  number       = {30256},
  year         = {2022},
  doi          = {10.3386/w30256}
}

@article{briola2023anatomy,
  author       = {Briola, Antonio and Vidal-Tom{\'a}s, David and Wang, Yuanrong and Aste, Tomaso},
  title        = {Anatomy of a Stablecoin's Failure: The {Terra-Luna} Case},
  journal      = {Finance Research Letters},
  volume       = {51},
  pages        = {103358},
  year         = {2023},
  doi          = {10.1016/j.frl.2022.103358}
}

@article{sankaewtong2026tracing,
  author       = {Sankaewtong, Krongtum and Kitzler, Stefan and Haslhofer, Bernhard and Ikeda, Yuichi},
  title        = {Tracing Stablecoin Contagion during the {USDC} Depeg after the {Silicon Valley Bank} Collapse},
  journal      = {arXiv preprint arXiv:2606.07442},
  year         = {2026}
}

@article{deblasis2023intelligent,
  author       = {De Blasis, Riccardo and Galati, Luca and Webb, Alexander and Webb, Robert I.},
  title        = {Intelligent Design: Stablecoins ({I}n)stability and Collateral during Market Turbulence},
  journal      = {Financial Innovation},
  number       = {1},
  volume       = {9},
  pages        = {85},
  year         = {2023},
  doi          = {10.1186/s40854-023-00492-4}
}

@article{gadzinski2024break,
  author       = {Gadzinski, Gregory and Castello, Alessio and Liuzzi, Vito and Sargenti, Patrice},
  title        = {Break a Peg! {A} Study of Stablecoin Co-Instability},
  journal      = {International Review of Financial Analysis},
  volume       = {96},
  pages        = {103608},
  year         = {2024},
  doi          = {10.1016/j.irfa.2024.103608}
}

@misc{fed2025shadow,
  author       = {Du, Chuan and Sonawane, Ria and Watsky, Cy},
  title        = {In the Shadow of Bank Runs: Lessons from the {Silicon Valley Bank} Failure and Its Impact on Stablecoins},
  year         = {2025},
  month        = dec,
  doi          = {10.17016/2380-7172.3958},
  howpublished = {{FEDS} Notes, Board of Governors of the Federal Reserve System},
  url          = {https://www.federalreserve.gov/econres/notes/feds-notes/in-the-shadow-of-bank-run-lessons-from-the-silicon-valley-bank-failure-and-its-impact-on-stablecoins-20251217.html}
}

@techreport{ahmed2024public,
  author       = {Ahmed, Rashad and Aldasoro, I{\~n}aki and Duley, Chanelle},
  title        = {Public Information and Stablecoin Runs},
  institution  = {Bank for International Settlements},
  type         = {BIS Working Papers},
  number       = {1164},
  year         = {2024},
  url          = {https://www.bis.org/publ/work1164.htm}
}

@techreport{anadu2023runs,
  author       = {Anadu, Kenechukwu and Azar, Pablo D. and Cipriani, Marco and Eisenbach, Thomas M. and Huang, Catherine and Landoni, Mattia and La Spada, Gabriele and Macchiavelli, Marco and Malfroy-Camine, Antoine and Wang, J. Christina},
  title        = {Runs and Flights to Safety: Are Stablecoins the New Money Market Funds?},
  institution  = {Federal Reserve Bank of New York},
  type         = {Staff Reports},
  number       = {1073},
  year         = {2023},
  doi          = {10.59576/sr.1073},
  url          = {https://www.newyorkfed.org/research/staff_reports/sr1073}
}

@article{gorton2023taming,
  author       = {Gorton, Gary B. and Zhang, Jeffery Y.},
  title        = {Taming Wildcat Stablecoins},
  journal      = {University of Chicago Law Review},
  number       = {3},
  volume       = {90},
  pages        = {909--972},
  year         = {2023},
  url          = {https://chicagounbound.uchicago.edu/uclrev/vol90/iss3/3/}
}

@techreport{bertsch2023stablecoins,
  author       = {Bertsch, Christoph},
  title        = {Stablecoins: Adoption and Fragility},
  institution  = {Sveriges Riksbank},
  type         = {Working Paper Series},
  number       = {423},
  year         = {2023},
  url          = {https://www.riksbank.se/globalassets/media/rapporter/working-papers/2023/no.-423-stablecoins-adoption-and-fragility.pdf}
}

@article{eichengreen2025devaluation,
  author       = {Eichengreen, Barry and Nguyen, My T. and Viswanath-Natraj, Ganesh},
  title        = {Stablecoin Devaluation Risk},
  journal      = {The European Journal of Finance},
  number       = {11},
  volume       = {31},
  pages        = {1469--1496},
  year         = {2025},
  doi          = {10.1080/1351847X.2025.2505757}
}

@article{ma2023stablecoin,
  author       = {Ma, Yiming and Zeng, Yao and Zhang, Anthony Lee},
  title        = {Stablecoin Runs and the Centralization of Arbitrage},
  journal      = {The Review of Financial Studies},
  year         = {2026},
  doi          = {10.1093/rfs/hhag072},
  note         = {Advance online publication, Article hhag072, September 3, 2026}
}

@article{diamond1983bank,
  author       = {Diamond, Douglas W. and Dybvig, Philip H.},
  title        = {Bank Runs, Deposit Insurance, and Liquidity},
  journal      = {Journal of Political Economy},
  number       = {3},
  volume       = {91},
  pages        = {401--419},
  year         = {1983},
  doi          = {10.1086/261155}
}

@inproceedings{ron2013quantitative,
  author       = {Ron, Dorit and Shamir, Adi},
  title        = {Quantitative Analysis of the Full {Bitcoin} Transaction Graph},
  booktitle    = {Financial Cryptography and Data Security (FC)},
  pages        = {6--24},
  publisher    = {Springer},
  year         = {2013},
  doi          = {10.1007/978-3-642-39884-1_2}
}

@inproceedings{meiklejohn2013fistful,
  author       = {Meiklejohn, Sarah and Pomarole, Marjori and Jordan, Grant and Levchenko, Kirill and McCoy, Damon and Voelker, Geoffrey M. and Savage, Stefan},
  title        = {A Fistful of Bitcoins: Characterizing Payments among Men with No Names},
  booktitle    = {Proceedings of the ACM Internet Measurement Conference (IMC)},
  pages        = {127--140},
  year         = {2013},
  doi          = {10.1145/2504730.2504747}
}

@inproceedings{victor2020address,
  author       = {Victor, Friedhelm},
  title        = {Address Clustering Heuristics for {Ethereum}},
  booktitle    = {Financial Cryptography and Data Security (FC)},
  pages        = {617--633},
  publisher    = {Springer},
  year         = {2020},
  doi          = {10.1007/978-3-030-51280-4_33}
}

@inproceedings{chen2020traveling,
  author       = {Chen, Weili and Zhang, Tuo and Chen, Zhiguang and Zheng, Zibin and Lu, Yutong},
  title        = {Traveling the Token World: A Graph Analysis of {Ethereum} {ERC20} Token Ecosystem},
  booktitle    = {Proceedings of The Web Conference (WWW)},
  pages        = {1411--1421},
  year         = {2020},
  doi          = {10.1145/3366423.3380215}
}

@article{xiang2024babd,
  author       = {Xiang, Yuexin and Lei, Yuchen and Bao, Ding and Li, Tiantian and Yang, Qingqing and Liu, Wenmao and Ren, Wei and Choo, Kim-Kwang Raymond},
  title        = {{BABD}: A {Bitcoin} Address Behavior Dataset for Pattern Analysis},
  journal      = {IEEE Transactions on Information Forensics and Security},
  volume       = {19},
  pages        = {2171--2185},
  year         = {2024},
  doi          = {10.1109/TIFS.2023.3347894}
}

@article{weber2019antimoney,
  author       = {Weber, Mark and Domeniconi, Giacomo and Chen, Jie and Weidele, Daniel Karl I. and Bellei, Claudio and Robinson, Tom and Leiserson, Charles E.},
  title        = {Anti-Money Laundering in {Bitcoin}: Experimenting with Graph Convolutional Networks for Financial Forensics},
  journal      = {arXiv preprint arXiv:1908.02591},
  year         = {2019}
}

@inproceedings{elmougy2023demystifying,
  author       = {Elmougy, Youssef and Liu, Ling},
  title        = {Demystifying Fraudulent Transactions and Illicit Nodes in the {Bitcoin} Network for Financial Forensics},
  booktitle    = {Proceedings of the 29th ACM SIGKDD Conference on Knowledge Discovery and Data Mining (KDD)},
  pages        = {3979--3990},
  year         = {2023},
  doi          = {10.1145/3580305.3599803}
}

@article{juvinski2026stableaml,
  author       = {Juvinski, Luciano and Li, Haochen and Brini, Alessio},
  title        = {{StableAML}: Machine Learning for Behavioral Wallet Detection in Stablecoin Anti-Money Laundering on {Ethereum}},
  journal      = {Blockchain},
  number       = {2},
  volume       = {4},
  pages        = {0007},
  year         = {2026},
  doi          = {10.55092/blockchain20260007}
}

@article{griffin2020bitcoin,
  author       = {Griffin, John M. and Shams, Amin},
  title        = {Is {Bitcoin} Really Untethered?},
  journal      = {The Journal of Finance},
  number       = {4},
  volume       = {75},
  pages        = {1913--1964},
  year         = {2020},
  doi          = {10.1111/jofi.12903}
}

@article{ante2021influence,
  author       = {Ante, Lennart and Fiedler, Ingo and Strehle, Elias},
  title        = {The Influence of Stablecoin Issuances on Cryptocurrency Markets},
  journal      = {Finance Research Letters},
  volume       = {41},
  pages        = {101867},
  year         = {2021},
  doi          = {10.1016/j.frl.2020.101867}
}

@article{wei2018impact,
  author       = {Wei, Wang Chun},
  title        = {The Impact of {Tether} Grants on {Bitcoin}},
  journal      = {Economics Letters},
  volume       = {171},
  pages        = {19--22},
  year         = {2018},
  doi          = {10.1016/j.econlet.2018.07.001}
}

@article{grobys2022tether,
  author       = {Grobys, Klaus and Huynh, Toan Luu Duc},
  title        = {When {Tether} Says ``Jump!'' {Bitcoin} Asks ``How Low?''},
  journal      = {Finance Research Letters},
  volume       = {47},
  pages        = {102644},
  year         = {2022},
  doi          = {10.1016/j.frl.2021.102644}
}

@article{herremans2022forecasting,
  author       = {Herremans, Dorien and Low, Kah Wee},
  title        = {Forecasting {Bitcoin} Volatility Spikes from Whale Transactions and {CryptoQuant} Data Using {Synthesizer} {Transformer} Models},
  journal      = {IEEE Access},
  volume       = {13},
  pages        = {117788--117807},
  year         = {2025},
  doi          = {10.1109/ACCESS.2025.3584243}
}

@article{lee2025stablecoin,
  author       = {Lee, Yi-Hsi and Chiu, Yu-Fen and Hsieh, Ming-Hua},
  title        = {Stablecoin Depegging Risk Prediction},
  journal      = {Pacific-Basin Finance Journal},
  volume       = {90},
  pages        = {102640},
  year         = {2025},
  doi          = {10.1016/j.pacfin.2024.102640}
}

@article{mukhia2025early,
  author       = {Mukhia, Kundan and Sharma, Buddha Nath and Luwang, Salam Rabindrajit and Nurujjaman, Md. and Hens, Chittaranjan and Saha, Suman and Chakraborty, Tanujit},
  title        = {Early-Warning Signals of Political Risk in Stablecoin Markets: Human and Algorithmic Behavior Around the 2024 {U.S.} Election},
  journal      = {arXiv preprint arXiv:2512.00893},
  year         = {2025}
}

@misc{visa2026retail,
  author       = {{Visa}},
  title        = {Stablecoin Transactions},
  howpublished = {{Visa Onchain Analytics Dashboard}},
  note         = {Accessed: Oct. 6, 2026},
  url          = {https://visaonchainanalytics.com/transactions}
}

@misc{chainalysis2021ecosystem,
  author       = {{Chainalysis Team}},
  title        = {Cryptocurrency Ecosystem Comparison: {Bitcoin} vs. {Ethereum} vs. Stablecoins},
  year         = {2021},
  month        = jul,
  note         = {{Chainalysis}. Accessed: Oct. 6, 2026},
  url          = {https://www.chainalysis.com/blog/cryptocurrency-ecosystem-bitcoin-ethereum-stablecoins/}
}

@article{jaccard1912,
  author       = {Jaccard, Paul},
  title        = {The Distribution of the Flora in the Alpine Zone},
  journal      = {New Phytologist},
  number       = {2},
  volume       = {11},
  pages        = {37--50},
  year         = {1912},
  doi          = {10.1111/j.1469-8137.1912.tb05611.x}
}

@misc{coinbase_exchange_api,
  author       = {{Coinbase}},
  title        = {Exchange {REST API} Requests},
  note         = {{Coinbase} Developer Documentation. Accessed: Oct. 13, 2026},
  url          = {https://docs.cdp.coinbase.com/exchange/rest-api/requests}
}

@misc{polizu2023stablecoins,
  author       = {Polizu, Cristina and Garg, Anoop and de la Mata, Miguel},
  title        = {Stablecoins: A Deep Dive into Valuation and Depegging},
  year         = {2023},
  month        = sep,
  howpublished = {{S\&P Global}},
  url          = {https://www.spglobal.com/en/research-insights/special-reports/stablecoins-a-deep-dive-into-valuation-and-depegging}
}

@techreport{kosse2023stablecoin,
  author       = {Kosse, Anneke and Glowka, Marc and Mattei, Ilaria and Rice, Tara},
  title        = {Will the Real Stablecoin Please Stand Up?},
  institution  = {Bank for International Settlements},
  type         = {BIS Papers},
  number       = {141},
  year         = {2023},
  url          = {https://www.bis.org/publ/bppdf/bispap141.pdf}
}

\end{document}